\documentclass[aps,prl,reprint,superscriptaddress,nobibnotes]{revtex4-2}

\usepackage[T1]{fontenc}
\usepackage[utf8]{inputenc}
\usepackage{lmodern}
\usepackage{graphicx}
\usepackage{amsmath,amssymb,bm}
\usepackage{siunitx}
\usepackage{dcolumn}
\usepackage{booktabs}
\usepackage{xspace}
\usepackage{microtype}
\usepackage{hyperref}
\usepackage{placeins}
\usepackage{multirow}

\hypersetup{
colorlinks=true,
linkcolor=blue, citecolor=blue, urlcolor=blue,
pdftitle={Graphene as a Backbone for Global Phase Coherence in Disordered Superconductors}, 
pdfauthor={Ron Nordman}
}

\graphicspath{{figs/}}

\begin{document}

\title{Graphene as a Backbone for Global Phase Coherence in Disordered Superconductors}

\author{Ron Nordman}
\email{ronv@campus.technion.ac.il}
\affiliation{Department of Physics, Technion - Israel Institute of Technology, Haifa 3200003, Israel}

\author{Irina Volotsenko}
\affiliation{Department of Physics, Bar-Ilan University, Ramat-Gan 5290002, Israel}

\author{Partha Sarathi Banerjee}
\affiliation{Department of Physics, Indian Institute of Technology Delhi, Hauz Khas, New Delhi 110016, India}

\author{Boris Minkovich}
\affiliation{Department of Electrical and Computer Engineering, Technion - Israel Institute of Technology 3200003, Haifa, Israel}

\author{Ilya Goykhman}
\affiliation{Institute of Applied Physics, The Faculty of Science and The Center for Nanoscience and Nanotechnology, The Hebrew University of Jerusalem, Jerusalem 91904, Israel.}

\author{Efrat Shimshoni}
\affiliation{Department of Physics, Bar-Ilan University, Ramat-Gan 5290002, Israel}

\author{Aviad Frydman}
\affiliation{Department of Physics, Bar-Ilan University, Ramat-Gan 5290002, Israel}

\author{Amit Keren}
\email{phkeren@technion.ac.il}
\affiliation{Department of Physics, Technion - Israel Institute of Technology, Haifa 3200003, Israel}

\begin{abstract}

Disordered superconductors near the superconductor–insulator transition possess fragile global phase coherence. Unlike previous transport studies, we measure supercurrents in pristine disordered indium oxide and hybridized with graphene, using a thermodynamic probe. We observe enhanced $T_c$ despite equal stiffness at low temperatures, persistent currents where pristine films cannot sustain them, and increased barriers to collective phase slips, indicating suppression of phase fluctuations. These findings identify graphene as a two-dimensional backbone that stabilizes global phase coherence.

\end{abstract}

\maketitle


\textit{Introduction}---Amorphous indium oxide (aInO) has long served as an archetypal model for investigating the superconductor--insulator transition (SIT) \cite{Gantmakher2010,Hebard1990}. Theoretical and experimental studies have established that close to this transition, the superconducting state becomes strongly inhomogeneous \cite{Kowal1994,Ghosal2001}. Rather than a uniform condensate, the system forms a network of superconducting puddles coupled by weak links, even while local pairing correlations persist \cite{Sherman2012}.

The inherent suppression of macroscopic stiffness in these highly disordered networks has garnered interest beyond fundamental SIT physics, driven by the emergence of disordered superconductors as critical building blocks for high-impedance quantum circuits \cite{Grnhaupt2019,Samkharadze2016}. These materials provide the high sheet kinetic inductance $L_k^\square$ required for superinductors in fluxonium qubits and protected quantum processors \cite{Manucharyan2009,Bell2012}. However, a fundamental trade-off exists. The strong disorder required for high inductance renders the macroscopic quantum state sensitive to thermal phase fluctuations \cite{Emery1995,Khvalyuk2024,Charpentier2025}. A key challenge is therefore to stabilize superconducting currents against thermal fluctuations while retaining a large kinetic inductance.

Coupling disordered superconductors to two-dimensional materials offers a pathway to address this challenge. Owing to its high mobility and tunable carrier density, graphene provides an ideal platform to study proximitized superconducting films \cite{Heersche2007,BenShalom2015}. Theoretical models predict that graphene can stabilize the superconducting state by mediating long-range coupling between disordered grains \cite{Feigelman2008} and suppressing phase fluctuations \cite{Lutchyn2008}. Recent work on gated aInO coupled to graphene demonstrated a gate-dependent enhancement of $T_c$, reaching a maximum near the Dirac point \cite{Daptary2022}. Here we examine whether graphene can stabilize macroscopic circulating currents without a comparable increase in low-temperature superfluid stiffness. In this work, we utilize a direct-current Stiffnessometer \cite{Mangel2020} to investigate the global superfluid stiffness and supercurrent dynamics of macroscopic aInO rings and their hybrids with graphene.


\textit{Experimental Details}---The aInO films are fabricated by electron-gun evaporation of 99.999\% pure In$_2$O$_3$ onto ring-shaped Si/SiO$_2$ substrates ($r_{\mathrm{in}}=0.5$ mm, $r_{\mathrm{out}}=2.5$ mm). Deposition is performed in an O$_2$ partial pressure of $10^{-5}$~mbar, close to the SIT. For hybrid samples, monolayer CVD graphene is transferred to the substrate prior to aInO deposition to ensure a direct proximity interface. We investigate three pairs of samples with aInO thicknesses $d$ of 50, 80, and 150 nm. The pristine and hybrid rings for each thickness pair were deposited simultaneously in the same growth conditions. More on sample preparation is given in the Supplemental Material (SM)~\cite{SM}.

\begin{figure*}[t]
    \centering
    \includegraphics[width=0.95\linewidth]{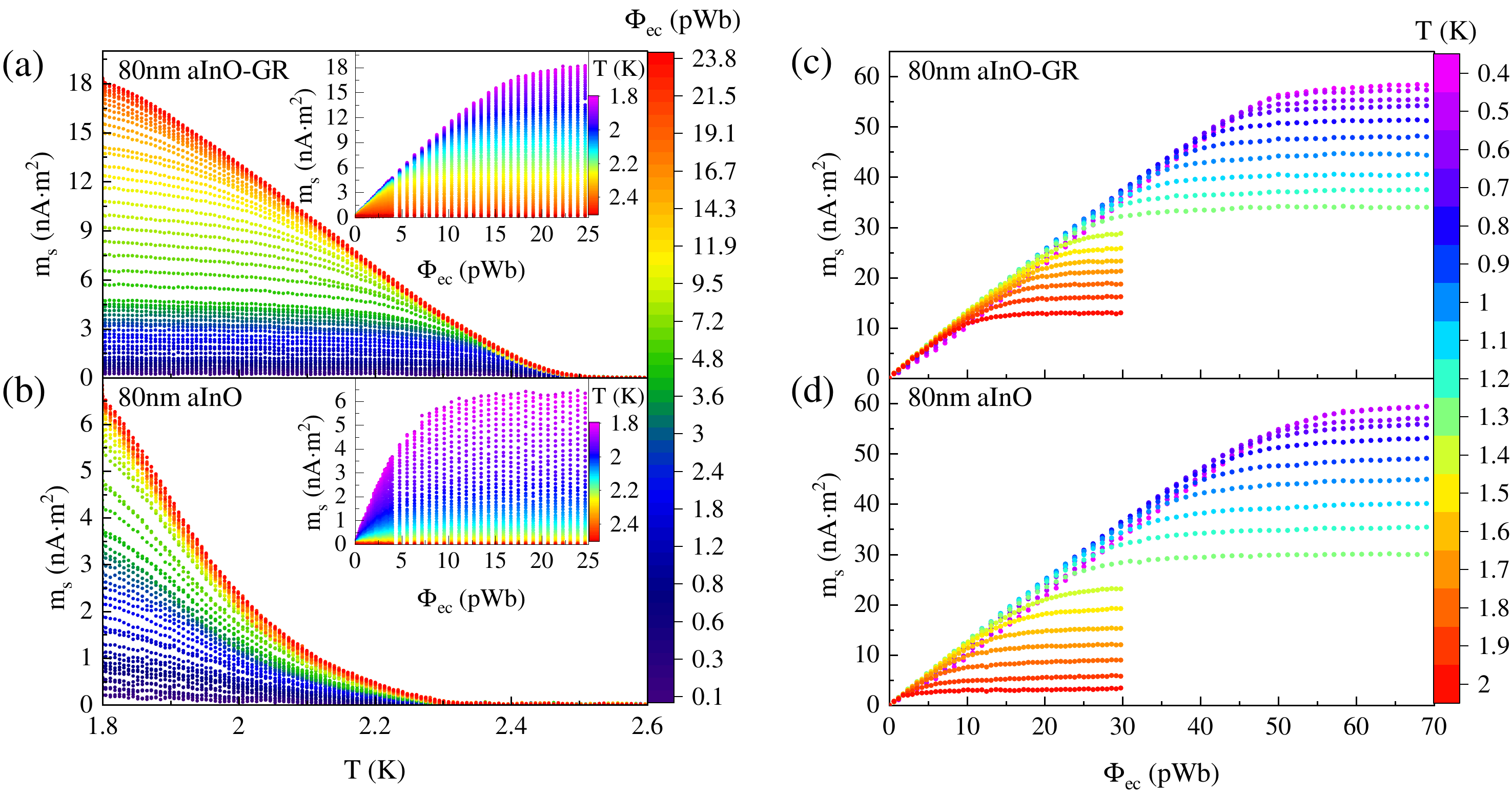}
    \caption{{Magnetic moment measurements of the 80~nm pair.}
    (a, b) $^4$He temperature range: $m_s(T)$ for the (a) aInO-GR ring and (b) pristine aInO ring, at different EC fluxes $\Phi_{\mathrm{ec}}$ (color scale). Insets: $m_s$ versus $\Phi_{\mathrm{ec}}$ at representative temperatures.
    (c, d) $^3$He temperature range: $m_s$ versus $\Phi_{\mathrm{ec}}$ for the (c) aInO-GR ring and (d) pristine aInO ring at fixed temperatures (color scale).}
    \label{fig:MT}
\end{figure*}

The Stiffnessometer is an add-on to a Quantum Design MPMS3 SQUID magnetometer \cite{MPMS3_manual,MPMS3_appnote} equipped with a home-built superconducting NbTi excitation coil (EC), threading the ring perpendicularly. The EC generates a purely azimuthal vector potential $\mathbf{A}_{\mathrm{ec}}$ at the ring's position while maintaining negligible stray magnetic fields ($B \approx 0$)  \cite{Khanukov2022}. The magnetometer measures the magnetic moment $m_s$ of the ring in the direction of the EC. The Stiffnessometer is a thermodynamic probe decoupling the stiffness measurements from vortex physics \cite{Khanukov2022} and geometrical magnetization factors \cite{Mangel2020}. 

We determine the global superfluid stiffness $\rho_s$ by probing the linear London response,  $\mathbf{j}_s = -\rho_s\mathbf{A}_{\mathrm{tot}}$, to the applied vector potential. The total vector potential $\mathbf{A}_{\mathrm{tot}}$ comprises the EC $\mathbf{A}_{\mathrm{ec}}=\Phi_\mathrm{ec}/2\pi r\,\hat{\boldsymbol{\theta}}$ and the screening contribution $\mathbf{A}_s$, where $\Phi_{\mathrm{ec}}$ is the flux induced by the EC. Modeling the system within Ginzburg-Landau (GL) theory for a thin film ($d \ll \lambda$), the supercurrent density is treated as a current sheet at $z=0$
\begin{equation}
\mathbf{j}_s(r,z)\,=\,\frac{|f|^2}{\mu_0\,\Lambda}\left(\frac{\Phi_0}{2\pi}\,\nabla\phi - \mathbf{A}_{\mathrm{tot}}\right)\delta(z),
\label{eq:2D-London}
\end{equation}
where $\Lambda$ is the Pearl length~\cite{Pearl1964}, $f=\psi/\psi_{\infty}$ is the normalized order parameter (OP) amplitude, and $\Phi_0=h/2e$ is the flux quantum. The circulating supercurrent $\mathbf{j}_s$ generates $m_s$. Unlike transport measurements, where an apparent zero resistance may reflect finite experimental resolution rather than truly dissipationless conduction, the observation of a persistent circulating supercurrent provides direct evidence of macroscopic phase coherence around the entire ring.

Under a zero-gauge-field-cooling (ZGFC) protocol, the system enforces a uniform phase winding $\nabla \phi = (w/r)\hat{\boldsymbol{\theta}}$ with the integer $w=0$, whereas in a gauge-field-cooling (GFC) protocol, $w$ adapts such that $\mathbf{j}_s\rightarrow 0$ [see End Matter (EM)]. Because the winding number $w$ is quantized, small variations in ${A}_{\mathrm{ec}}$ leave $w$ unchanged, maintaining a linear response between $\mathbf{j}_s$ and $\mathbf{A}_{\mathrm{tot}}$. This linear regime persists until the induced flux reaches a critical value $\Phi_c$, at which the OP amplitude is locally suppressed, permitting a phase slip (change in $w$) and the breakdown of linearity \cite{Gavish2021}. Such a phase slip is analogous to a vortex crossing the ring from the inner to the outer rim. Within this linear regime, we convert the measured $m_s$ to $\Lambda$, directly yielding the 2D superfluid stiffness $\rho_s^{2\mathrm{D}} \equiv 1/\mu_0\Lambda$, as detailed in the EM.

We first characterize the temperature and flux dependence of $m_s$ in hybrid aInO–graphene (aInO-GR) and pristine aInO $80$~nm rings, following the GFC protocol [Fig.\hyperref[fig:MT]{~\ref{fig:MT}(a,b)}]. Recasting the same data versus $\Phi_{\mathrm{ec}}$ at fixed temperatures [insets of Fig.\hyperref[fig:MT]{~\ref{fig:MT}(a,b)}] highlights the linearity in the low-flux regime, where $m_s \propto \Phi_{\mathrm{ec}}$. In the critical-flux regime, this linear relation breaks down at a critical flux $\Phi_c$, and $m_s$ progressively saturates, marking the breakdown of Eq.~\eqref{eq:2D-London}. To extend the temperature range down to $0.4$~K, we perform complementary measurements under the ZGFC protocol using a $^3$He insert [Fig.\hyperref[fig:MT]{~\ref{fig:MT}(c,d)}]. The GFC and ZGFC protocols yield similar results as demonstrated in the SM.

\begin{figure}[t]
    \centering
    \includegraphics[width=1\linewidth]{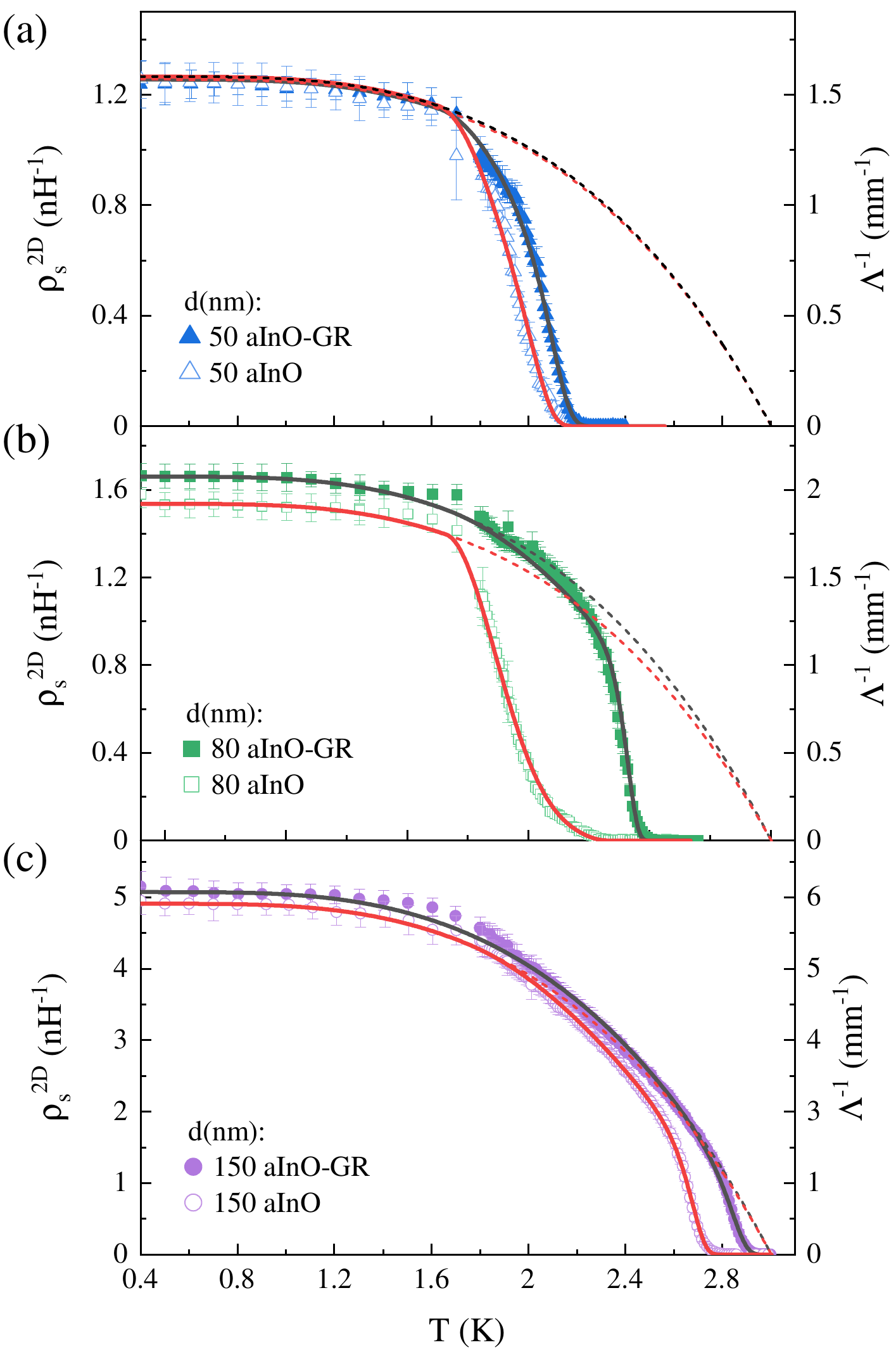}
    \caption{(a)-(c) 2D superfluid stiffness $\rho_s^{2\mathrm{D}}$ vs $T$ for 50, 80, and 150~nm thicknesses in units of nH$^{-1}$. Filled (open) symbols denote hybrid aInO-GR, (pristine aInO) rings, combining measurements from $^4$He and $^3$He setups. The corresponding $\Lambda^{-1}$ is shown on the right axis. Black and red solid lines are theoretical fits for hybrid and pristine, respectively. Dashed black and red lines show the common temperature factor $D(T)$ [Eq.~\eqref{eq:envelope}], scaled by $\rho_h^0$ and $\rho_p^0$, respectively (see text).}
    \label{fig:stiffness}
\end{figure}

During $^3$He measurements at the lowest temperatures ($T \lesssim 1.5$~K), a deviation from the expected linear magnetic moment response is observed in the low-flux regime due to a self-induced diamagnetic response along the EC itself. Because this residual signal saturates rapidly with increasing flux, we isolate the genuine sample response by performing the $\rho_s^{\mathrm{2D}}$ extraction at high applied fluxes but smaller than $\Phi_c$. In this range, the background contribution is constant while the sample remains in the linear regime. More details are given in the SM.

Using the same apparatus, we also perform time-dependent ring magnetization measurements following the GFC protocol. The magnetic moment is monitored for several hours at a fixed temperature.


\textit{Results}---Fig.~\ref{fig:stiffness} displays $\rho_s^{2\mathrm{D}}$ (in $\mathrm{nH}^{-1}$) and the corresponding $\Lambda^{-1}$ (in $\mathrm{mm}^{-1}$) as a function of $T$ for all thicknesses. The transition temperature is consistently higher in the presence of graphene by \(\sim 0.1\)-\(0.2\)~K for all three thickness pairs. At the lowest measured temperatures, however, the stiffness of both the pristine and hybrid rings saturates to similar values, following an identical trend. 
For comparison, we obtain Pearl length of $\Lambda=1/1.6~\mathrm{mm}^{-1}=0.625~\mathrm{mm}$ at $0.4$~K for the 50~nm pristine films. The lowest-temperature stiffness energy reported by Khvalyuk \emph{et al.} for 40~nm pristine films with $T_c=2.2$~K is $\rho^{2D}_s=4.4$~K~\cite{Khvalyuk2024}. This translates to $\Lambda \simeq 1.42\,\mathrm{mm}$, roughly a factor of 2 larger than our value. However, because the thickness $d$, level of disorder, and measurement technique differ, a direct quantitative comparison is not warranted.

\begin{figure}[t]
    \centering
    \includegraphics[width=0.9\linewidth]{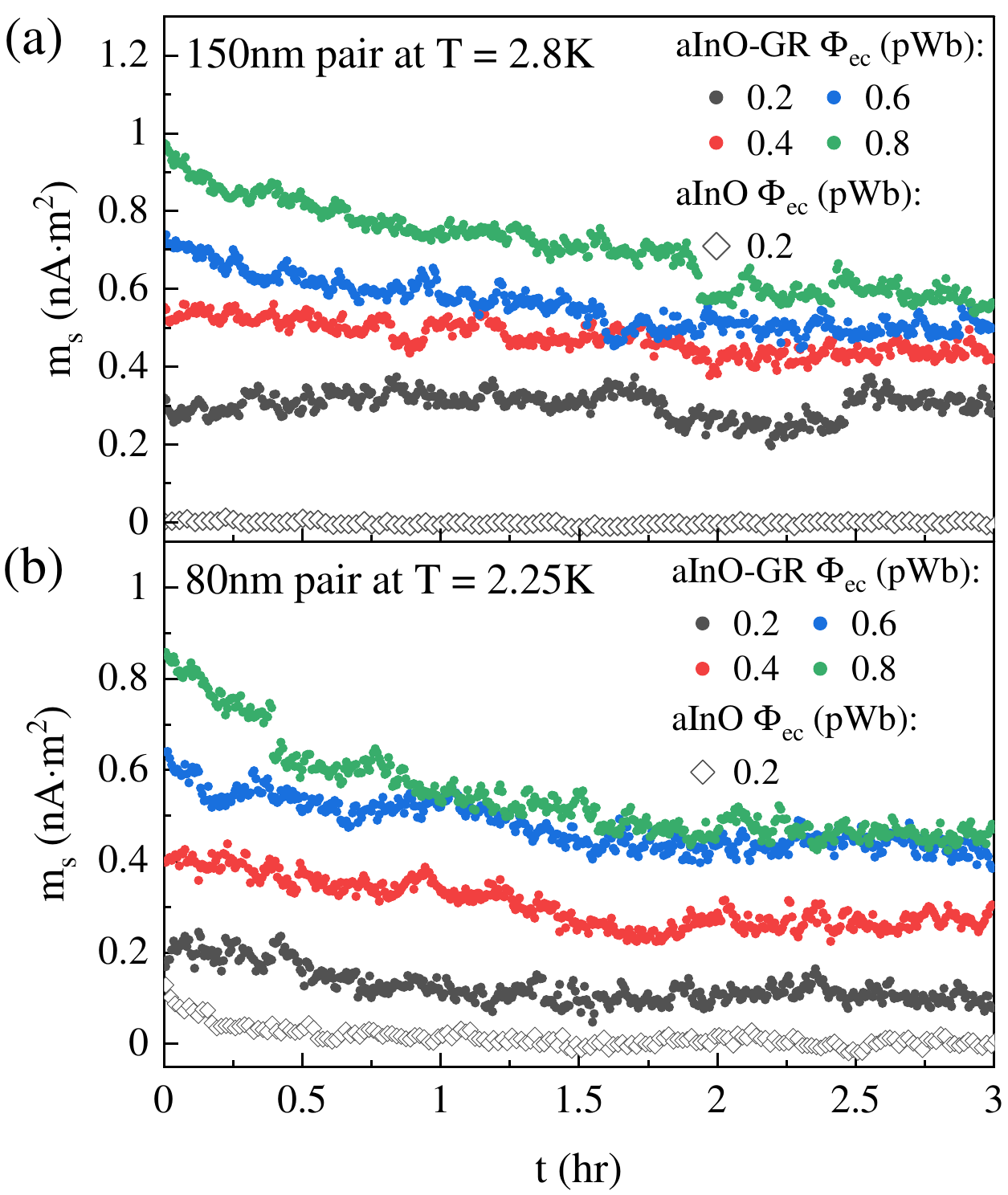}
    \caption{{Supercurrent stability at low flux.}
    (a) $m_s(t)$ for the 150~nm pair at $T=2.8$~K: aInO-GR ring at $\Phi_{\mathrm{ec}}=0.2$-$0.8$~pWb (filled circles) and pristine aInO ring at $\Phi_{\mathrm{ec}}=0.2$~pWb (open diamonds).
    (b) $m_s(t)$ for the 80~nm pair at $T=2.25$~K: same flux as in (a).}
    \label{fig:Mt_combined}
\end{figure}

To examine how graphene affects the stability of the induced supercurrent, we compare the relaxation of the magnetic response in pristine and hybrid rings within the low-flux regime ($\Phi_{\mathrm{ec}}\ll\Phi_c$). Fig.\hyperref[fig:Mt_combined]{~\ref{fig:Mt_combined}(a,b)} demonstrates the stabilizing role of graphene by comparing the time-dependent magnetization at an elevated temperature approaching $T_c$. While the pristine rings exhibit a negligible superconducting response---showing either no discernible signal for the 150~nm film or a rapid relaxation to zero for the 80~nm film---the hybrid rings maintain substantial diamagnetic signals across the entire low-flux range. Most notably, for the 150~nm hybrid at the lowest flux ($\Phi_{\mathrm{ec}}=0.2$~pWb), the signal exhibits no detectable decay within the experimental time window, indicative of a persistent current exclusive to the hybrid film.

\begin{figure}[t]
    \centering
    \includegraphics[width=0.9\linewidth]{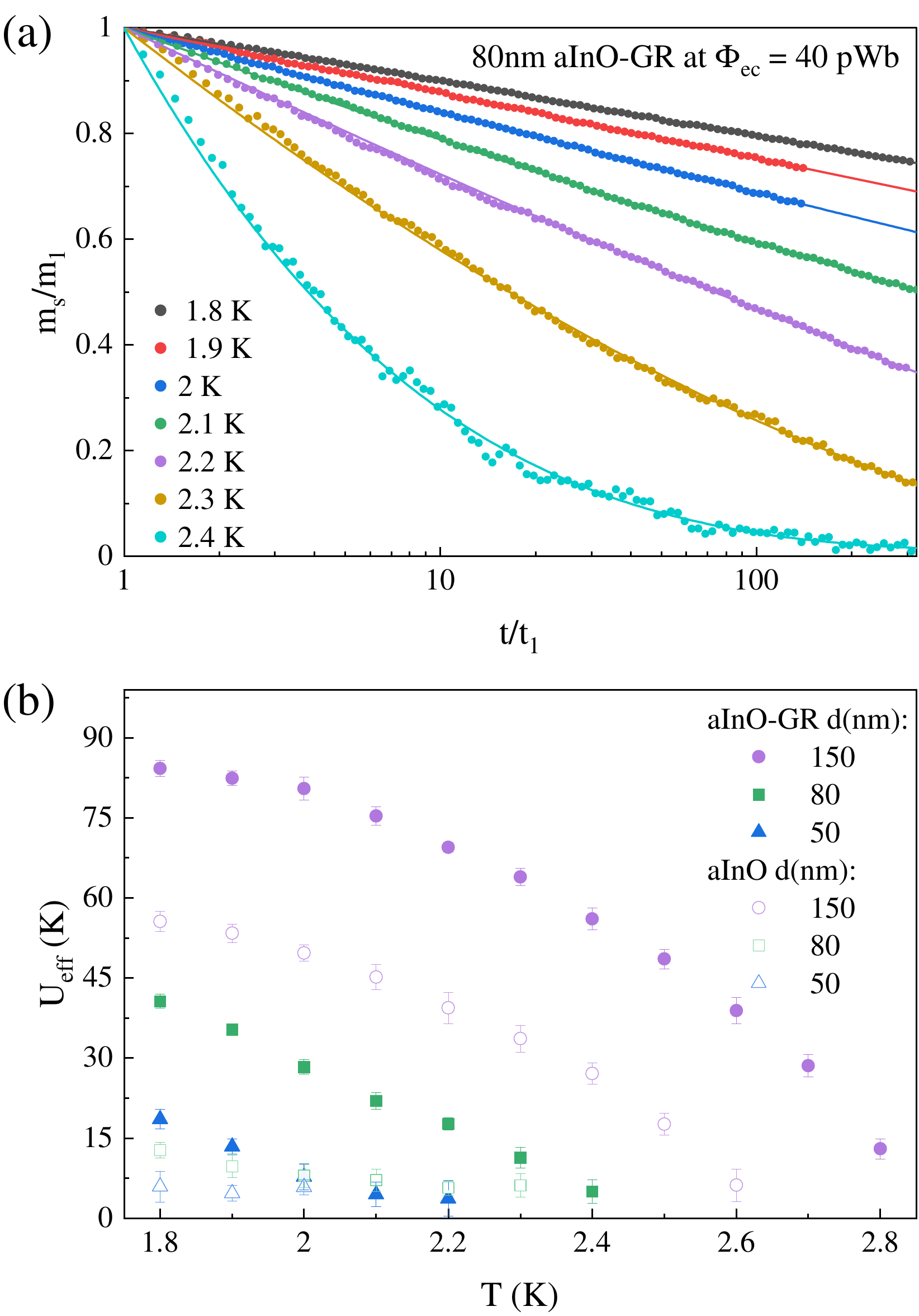} 
    \caption{{Magnetic moment relaxation and effective activation energy.}
    (a) $m_s(t)/m_1$ of the 80~nm aInO-GR ring at $\Phi_{\mathrm{ec}}=40$~pWb versus $t/t_1$ for $T=1.8$-$2.4$~K. Solid curves represent fits to the collective creep formula (see text).
    (b) Effective activation energy scale $U_{\mathrm{eff}}(T)$ extracted for all thicknesses. Filled symbols represent aInO-GR rings; open symbols depict pristine aInO rings.}
    \label{fig:Mt80}
\end{figure}

Finally, we address the relaxation in the critical-flux regime ($\Phi_{\mathrm{ec}}>\Phi_c$). We normalize $m_s$ by the first recorded value $m_1\equiv m_s(t_1)$ at $t_1\simeq30$~s, and plot $m_s(t)/m_1$ versus $t/t_1$. Representative data for the 80~nm hybrid ring are shown in Fig.\hyperref[fig:Mt80]{~\ref{fig:Mt80}(a)}. While the relaxation at low temperatures appears approximately logarithmic over the experimental time window, higher temperatures clearly exhibit a non-logarithmic, slower decay. The apparent logarithmic behavior at low temperatures is a consequence of the finite measurement duration; extended observation would be expected to reveal similar nonlinear curvature. The same behavior is found for all thicknesses in both pristine and hybrid rings.


\textit{Discussion}---As previously noted, aInO films exhibit an emergent granularity of the electronic state \cite{Kowal1994,Ghosal2001}. Hence, their superconducting state is best modeled as a random array of Josephson junctions connecting superconducting puddles via normal bridges. Within this model, the stiffness $\rho_s^{2D}$ is dictated by a typical Josephson coupling energy dominating the random network. For a sufficiently wide distribution of the random parameters, it is effectively proportional to the Josephson energy of a single bottleneck junction connecting superconducting puddles near the percolation threshold \cite{Spivak2008}.

To qualitatively capture the temperature-dependence of the stiffness, we adapt a phenomenological model for this junction as two superconducting ($S$) regions connected by a narrow normal ($N$) slab whose effective length $L(T)$ increases upon warming. We model its $T$-dependence by  
\begin{equation}
L_d(T)=\max\!\left(T-T_{1,d},0\right)^2\left\{1+\exp\!\left[\frac{T-T_{2,d}}{T_{\mathrm{w},d}}\right]\right\}
\label{eq:L}
\end{equation}
where $T_1$ marks the onset of growth in $L$, while $T_2$ and $T_{\mathrm{w}}$ set the crossover temperature and width of its more rapid increase. These three parameters are the same for each thickness pair $d$ of pristine (p) or hybrid (h) samples. 

In the pristine sample, an insulating region ($I$) separates the superconducting puddles, forming an SIS junction. A length scale $\ell_p$ characterizes the range of Josephson coupling through the junction via the normal-state conductance through the tunnel-barrier, $R_n^{-1}\propto\exp[-L(T)/\ell_p]$. Its superfluid stiffness is proportional to the critical current given by the Ambegaokar--Baratoff formula~\cite{Ambegaokar1963,AB_erratum,Zorin2006} (see Eq. (\ref{amb}) in the EM).

For the hybrid samples, the graphene ($G$) layer shunts the effective $N$-region, forming an SGS junction that we describe in the short ballistic limit~\cite{Titov2006,PhysRevB.82.134516}. The $T$-dependence of its critical current 
is approximately given by the function $D(T)$ (see EM), assuming phase-coherence of the carriers through the normal bridge. A finite dephasing length $\ell_h$ introduces a multiplicative factor $e^{-L(T)/\ell_h}$, which accounts for the suppression of phase-coherence.  

Thus, for each thickness $d$ and specimen $s=p,h$, the stiffness acquires the form
\begin{align}
\rho^{2D}_{d,s}(T)&=\rho^0_{d,s}D(T)P_{d,s}(T),\label{eq:model}\\
D(T)&=\delta_{\mathrm{BCS}}(\tau)\tanh\!\left[\frac{\alpha\delta_{\mathrm{BCS}}(\tau)}{2\tau}\right],\label{eq:envelope}\\
P_{d,s}(T)&=\exp[-L_d(T)/\ell_{d,s}]\,.\label{eq:attenuation}
\end{align}
Here, constant factors are absorbed into $\rho^0_{d,s}$ which is fixed by the measured low-temperature stiffness; $\tau=T/T_{\mathrm{pair}}$ where $T_{\mathrm{pair}}$ is the local pairing temperature at which the superconducting gap vanishes in the model; $\delta_{\mathrm{BCS}}(\tau)=\Delta(T)/\Delta(0)$ is a normalized BCS gap shape \cite{Tinkham2004}, $D(0)=1$ and $D(T\geq T_{\mathrm{pair}})=0$. The gap ratio is $\alpha=\Delta(0)/(k_{\mathrm B}T_{\mathrm{pair}})$~\cite{Johnston2013}. Common values of $\alpha$ and $T_{\mathrm{pair}}$ are adopted for all samples as a simplifying assumption. $L$ and $\ell$ are dimensionless under the normalization of Eq.~\eqref{eq:L}.

\begin{table}[t]
\centering
\normalsize
\setlength{\tabcolsep}{3pt}
\renewcommand{\arraystretch}{1.08}
\caption{Fit parameters for the three thickness pairs, with shared $\alpha=2.55(6)$ and $T_{\mathrm{pair}}=3.0~\mathrm{K}$.}
\label{tab:stiffness_params}

\begin{tabular*}{\columnwidth}{@{\extracolsep{\fill}}lccc@{}}
\toprule
Parameter & $50$ nm & $80$ nm & $150$ nm \\
\midrule

$T_1$ (K)
& $1.63(5)$ & $1.661(6)$ & $1.75(6)$ \\

$T_2$ (K)
& $2.07(3)$ & $2.341(8)$ & $2.614(7)$ \\

$T_{\mathrm{w}}$ (K)
& $0.082(8)$ & $0.042(2)$ & $0.052(2)$ \\

$\ell_p$
& $0.2(1)$ & $0.096(3)$ & $4.2(9)$ \\

$\ell_h$
& $0.5(3)$ & $3.6(7)$ & $2.0(5)\times10^2$ \\

$\rho_p^0$ (nH$^{-1}$)
& $1.27(7)$ & $1.54(6)$ & $4.9(2)$ \\

$\rho_h^0$ (nH$^{-1}$)
& $1.26(6)$ & $1.66(6)$ & $5.1(2)$ \\
\bottomrule
\end{tabular*}
\end{table}

Fits of Eqs.~\eqref{eq:L}--\eqref{eq:attenuation} are shown in Fig.~\ref{fig:stiffness} as solid red (SIS) and black (SGS) lines; dashed lines show $D(T)$ scaled by the corresponding $\rho^0$. The fit parameters are summarized in Table~\ref{tab:stiffness_params}. The fitted $\ell_h>\ell_p$ allows the hybrid stiffness to remain measurable to higher temperatures. Both $\rho^0$ and $\ell_{h,p}$ are largest for the 150~nm pair, whose hybrid requires an especially large $\ell_h$ because its measured stiffness persists nearly up to $T_{\mathrm{pair}}$. $T_1$, $T_2$, and $T_{\mathrm{w}}$ also vary with thickness, though more modestly.

Alternatively, the low-frequency dirty-limit Mattis--Bardeen response yields the same $D(T)$~\cite{Mattis1958,Annunziata2010}. Phase fluctuations can further suppress the stiffness~\cite{Mondal2011}. This model is basically the strong disorder limit of our Josephson model. But the fitted temperature dependence of $P_s(T)$ does not follow directly from that treatment. Film growth on graphene may also affect the disorder or local gap in aInO, though a uniform change throughout the much thicker film seems unlikely.

The successful description of the data by the weak-link model is consistent with the interpretation that the superconducting transition in these highly disordered films is governed primarily by thermal phase fluctuations while local pairing persists \cite{Emery1995,Charpentier2025}. This behavior distinguishes these hybrids from traditional proximity hybrids shunted by conventional metals, where the metal can suppress superconductivity \cite{Werthamer1963,bourgeois2003}.

To characterize the dynamics in the critical-flux regime, we analyze the supercurrent relaxation phenomenologically within the framework of collective creep \cite{Feigelman1989, Blatter1994}. While originally developed for vortex matter, this formalism broadly describes thermally activated transitions between metastable states in a complex energy landscape. In a highly disordered network carrying an induced supercurrent, this maps to macroscopic dissipation occurring via a cascade of localized phase slips. The practical form is (see EM):
\begin{equation}
\frac{m_s(t)}{m_1} = \left[ 1 + \frac{\mu k_B T}{U_{\mathrm{eff}}} \ln\!\left(\frac{t}{t_1}\right) \right]^{-1/\mu} \, ,
\label{eq:collective}
\end{equation}
where $U_{\mathrm{eff}}$ and $\mu$ are the effective activation energy scale and the glassy exponent, respectively.

By fitting Eq.~\eqref{eq:collective} to the relaxation data [Fig.\hyperref[fig:Mt80]{~\ref{fig:Mt80}(a)}], we extract $U_{\mathrm{eff}}(T)$ and $\mu(T)$ as fit parameters (see SM). The extracted glassy exponent consistently falls within the range $-1 \le \mu < 0$, which is associated with plastic creep dynamics \cite{Abulafia1996,Griessen1997}. Fig.\hyperref[fig:Mt80]{~\ref{fig:Mt80}(b)} presents the extracted $U_{\mathrm{eff}}(T)$. 

The relaxation behavior in both pristine and hybrid samples is consistent with thermally activated phase slips in the electronically inhomogeneous network. Although the low-temperature stiffness remains essentially identical between the pristine and hybrid films, the effective energy scale $U_{\mathrm{eff}}$ is systematically larger in the hybrid rings across all measured thicknesses. At $T=1.8$~K, this difference is present in the 50 and 150~nm pairs while both films are superconducting and their stiffnesses agree within the reported uncertainties.


\textit{Summary}---We have shown thermodynamically that coupling amorphous indium oxide to monolayer graphene extends the temperature range of measurable superfluid stiffness while retaining comparable low-temperature values. The hybrids sustain circulating currents where pristine rings show no detectable response or relax rapidly, and exhibit larger effective activation energies for current decay even at comparable stiffness.

We interpret this behavior as graphene providing a coherent two-dimensional backbone that mediates long-range coupling between weakly connected superconducting islands \cite{Feigelman2008,Lutchyn2008}. This extended coupling can hinder collective phase-slip events and preserve macroscopic coherence to higher temperatures. The SIS/SGS model captures the different thermal evolution of the stiffness within this picture. Our results suggest a route toward improving the robustness of high-impedance superconducting materials for quantum technologies \cite{Manucharyan2009,Grnhaupt2019} while preserving their large low-temperature kinetic inductance.


\textit{Acknowledgments} 
The measurements were performed at the Quantum Material Research (QMR) and 2D centers, Technion. We thank the QMR center manager Dr. Anna Eyal for excellent support. RN and AK are funded by the Israel Science Foundation, personal grant number 3909/24. IV and AF acknowledge support from the Israel Science Foundation grant numbers 331/25 and 1499/21. IG acknowledges the support of the European Research Council (ERC  StG 101042043) and the Ministry of Innovation, Science and Technology (Grant No. 4490). PSB's visit to Israel and the associated work is partially funded by SPARC Phase II project P2117 and by the International School at Bar-Ilan University.  


\textit{Data Availability}---The data that support the findings of this study are available from the corresponding author upon reasonable request.

\bibliographystyle{apsrev4-2}
\bibliography{refs}


\onecolumngrid 

\appendix
\section{\large{End Matter}}


\twocolumngrid 
\setcounter{equation}{0}
\renewcommand{\theequation}{A\arabic{equation}}

\setcounter{table}{0}
\renewcommand{\thetable}{B\arabic{table}}

\textit{Measurement protocols}---In a GFC protocol, a current $I_{\mathrm{ec}}$ is applied to the EC at $T>T_c$; the sample is then cooled below $T_c$ in the presence of the applied vector potential $\mathbf{A}_{\mathrm{ec}}$. At base temperature, the EC current is switched off, leaving a trapped supercurrent in the ring that produces $m_s$. The magnetic moment is recorded while slowly warming the sample through the transition.

In a ZGFC protocol, the sample is cooled in the absence of an external vector potential (\(A_{\mathrm{ec}}=0\)), ensuring a uniform superconducting phase (\(w=0\)). At fixed temperatures below \(T_c\) we ramp \(I_{\mathrm{ec}}\) slowly and record the moment \(m_s\) as a function of the EC flux.

\textit{Extraction of 2D superfluid stiffness}---In the linear regime, the system is governed by the GL equation for the dimensionless vector potential $A \equiv A_s/A_{\mathrm{ec}}(R_{\mathrm{pl}})$:
\begin{equation}
   A_{rr}+\frac{A_r}{r}-\frac{A}{r^{2}}+A_{zz}
    = \frac{|f|^2}{\Lambda}\left(A+\frac{R_{\mathrm{pl}}}{r}\right)\delta(z) \, ,
    \label{eq:GL-ring2} 
\end{equation}
where $A_{\mathrm{ec}}(R_{\mathrm{pl}})$ is the applied vector potential at the pickup loop radius $R_{\mathrm{pl}}$.
This equation is solved numerically, subjected to boundary conditions defined by the jump in the normal derivative of the potential across the superconducting ring \cite{Keren2022}. 

Using the dipole approximation we convert the measured magnetic moment to the sample-generated vector potential at the pickup loop by $A_s(R_{\mathrm{pl}}) = \left(\mu_0/4\pi R_{\mathrm{pl}}^2\right)m_s$. The measured ratio \(A \equiv A_s(R_{\mathrm{pl}})/A_{\mathrm{ec}}(R_{\mathrm{pl}})\) is then compared with the calculated one to extract \(\Lambda(T)\), and hence $\rho_s^{\mathrm{2D}} \equiv (\mu_0\Lambda)^{-1}$ or $L_k^\square\equiv\mu_0\Lambda$, for each temperature. This extraction is performed in the low–flux regime, where the OP obeys \(|f|^2\simeq1\).

\setcounter{equation}{0}
\renewcommand{\theequation}{B\arabic{equation}}

\textit{Phenomenological Model for Superfluid Stiffness}---The superconducting gap used in both junctions is
\begin{equation}\label{Delta_T}
\Delta(T)=\Delta_0\delta_{\mathrm{BCS}}(\tau),\qquad
\Delta_0=\alpha k_BT_{\mathrm{pair}}.
\end{equation}
The Josephson critical current is approximated by the Ambegaokar-Baratoff formula for an SIS junction \cite{Ambegaokar1963,AB_erratum},

\begin{equation}\label{amb}
I_c^{SIS}=\frac{\pi\Delta(T)}{2eR_n}
\tanh\left(\frac{\alpha\delta_{\mathrm{BCS}}(\tau)}{2\tau}\right).
\end{equation}

The normal-state tunneling conductance entering this expression is modeled as

\begin{equation}\label{R_n}
R_n^{-1}=\frac{e^2}{h}\exp\!\left[-\frac{L_0+L(T)}{\ell_p}\right],
\end{equation}

where $L_0>0$ is the temperature-independent baseline separation, expressed in the same model units as $L(T)$. Thus, $L(T)=0$ corresponds to a finite baseline barrier. Since the factor $e^{-L_0/\ell_p}$ is temperature independent, it cancels upon normalization, giving $I_c^{SIS}(T)/I_c^{SIS}(0)=D(T)P_p(T)$.

For the sinusoidal relation $I^{SIS}(\phi,T)=I_c^{SIS}(T)\sin\phi$, where $\phi$ is the superconducting phase difference across the junction, the zero-phase slope equals $I_c^{SIS}$. The superfluid stiffness obtained from the small-current response is therefore proportional to $I_c^{SIS}$~\cite{Baumgartner2021}. Absorbing the temperature-independent prefactor, including $e^{-L_0/\ell_p}$, into $\rho_p^0$ gives the SIS branch of Eq.~\eqref{eq:model}; $L_0$ is consequently not fitted separately.

For the SGS junctions, the coherent current $I^{coh}(\phi,T)$ can be evaluated using the theory of Refs.~\cite{Golubov2004,Titov2006,PhysRevB.82.134516}, which for propagating modes in the short-junction limit yields

\begin{equation}\label{Icoh_long}
I^{coh}(\phi,T)=\frac{4e}{\hbar}
\sum_{n=\pm}\sum_{q=-k_F}^{k_F}
\left(\frac{\partial\varepsilon_{n,q}}{\partial\phi}\right)
f(\varepsilon_{n,q}).
\end{equation}

Here, $q$ is the component of the wave vector parallel to the SN interface for a given Fermi momentum $k_F$, and $\varepsilon_{n,q}$ are the corresponding energies; $f(\varepsilon_{n,q})$ is the Fermi distribution function $f(\varepsilon_{n,q})=1/[1+\exp(\varepsilon_{n,q}/k_BT)]$. The energy eigenvalues $\varepsilon_{\pm,q}$ for these bound states are explicitly given by:
\begin{equation}\label{eq:S_andreev_levels}
\frac{\varepsilon_{\pm,q}}{\Delta(T)}
=\pm\sqrt{1-\mathcal T_q\sin^2(\phi/2)}.
\end{equation}
Here $\mathcal T_q=\cos^2\vartheta/(1-\sin^2\vartheta\cos^2\theta)$ is the normal-state transmission of mode $q$. The parallel wave vector $q$ is parametrized by $\vartheta=\arcsin(q/k_F)$, the angle of incidence to the SN interface, and $\theta$ is the normal-state propagation phase for each transverse mode. These normal-state quantities are held fixed when evaluating the temperature dependence of the coherent current.


Within the effective-junction description, the superfluid stiffness is proportional to the inverse Josephson inductance, and hence to the slope of the current-phase relation at $\phi=0$~\cite{Baumgartner2021}.
At zero phase, the Andreev levels lie at $\pm\Delta(T)$ for every mode. Their thermal occupation difference is $\tanh[\Delta(T)/(2k_BT)]$. Evaluating the zero-phase slope of Eq.~\eqref{Icoh_long} therefore gives
\begin{equation}\label{eq:SGS_slope}
\partial_\phi I^{coh}(0,T)=\frac{e\Delta(T)}{\hbar}\tanh\!\left[\frac{\Delta(T)}{2k_BT}\right]\sum_q\mathcal T_q.
\end{equation}
For fixed transmissions, normalization by the zero-temperature value gives
\begin{equation}\label{eq:SGS_normalized}
\frac{\partial_\phi I^{coh}(0,T)}{\partial_\phi I^{coh}(0,0)}=\frac{\Delta(T)}{\Delta_0}\tanh\!\left[\frac{\Delta(T)}{2k_BT}\right]=D(T),
\end{equation}
which is Eq.~\eqref{eq:envelope}. Multiplying the coherent current-phase relation by $P_h(T)=e^{-L(T)/\ell_h}$ then gives the SGS branch of Eq.~\eqref{eq:model}, with the baseline coupling included in $\rho_h^0$.

The amplitudes $\rho_p^0$ and $\rho_h^0$ are fixed to the mean of the seven lowest-temperature measurements of superfluid stiffness for each sample. For fitting, a fixed $0.2\%$ of each sample's $\rho^0$ is added in quadrature to its reported uncertainties. The fitted $T_2$ increases with thickness, describing the later rapid decrease of superfluid stiffness in thicker films.

\textit{Collective flux creep}---In this model the activation barrier is fundamentally formulated in terms of the supercurrent density $J$, scaling as $U(J) = (U_c/\mu)[(J_c/J)^\mu - 1]$. Because the Stiffnessometer geometry forces the induced screening current to physically percolate around the entire circumference of the ring, the measured magnetic moment is directly proportional to this circulating current density ($m_s \propto J$). We can therefore express the effective barrier directly in terms of the measured moment: $U(m_s) = (U_c/\mu)[(m_c/m_s)^\mu - 1]$. Integrating the Arrhenius rate equation, $\partial m_s/\partial t \propto -\exp[-U(m_s)/k_B T]$, yields the collective creep interpolation formula \cite{Yeshurun1996}. More details and fit parameters are given in the SM.

\end{document}


\title{Supplemental Material:\\ Graphene as a Backbone for Global Phase Coherence in Disordered Superconductors}

\author{Ron Nordman}
\email{ronv@campus.technion.ac.il}
\affiliation{Department of Physics, Technion - Israel Institute of Technology, Haifa 3200003, Israel}

\author{Irina Volotsenko}
\affiliation{Department of Physics, Bar-Ilan University, Ramat-Gan 5290002, Israel}

\author{Partha Sarathi Banerjee}
\affiliation{Department of Physics, Indian Institute of Technology Delhi, Hauz Khas, New Delhi 110016, India}

\author{Boris Minkovich}
\affiliation{Department of Electrical and Computer Engineering, Technion - Israel Institute of Technology 3200003, Haifa, Israel}

\author{Ilya Goykhman}
\affiliation{Institute of Applied Physics, The Faculty of Science and The Center for Nanoscience and Nanotechnology, The Hebrew University of Jerusalem, Jerusalem 91904, Israel.}

\author{Efrat Shimshoni}
\affiliation{Department of Physics, Bar-Ilan University, Ramat-Gan 5290002, Israel}

\author{Aviad Frydman}
\affiliation{Department of Physics, Bar-Ilan University, Ramat-Gan 5290002, Israel}

\author{Amit Keren}
\email{phkeren@technion.ac.il}
\affiliation{Department of Physics, Technion - Israel Institute of Technology, Haifa 3200003, Israel}

\maketitle

\setcounter{equation}{0}
\setcounter{figure}{0}
\setcounter{table}{0}
\setcounter{page}{1}
\renewcommand{\theequation}{S\arabic{equation}}
\renewcommand{\thefigure}{S\arabic{figure}}
\renewcommand{\thetable}{S\arabic{table}}

\section{CVD Graphene Transfer Process and Characterization}

\noindent \textit{Materials and Transfer Method}---Single-layer graphene on copper foil was obtained from Grolltex. Polycarbonate (PC), poly(propylene carbonate) (PPC), and all solvents were purchased from Sigma-Aldrich and used as received, without further purification.

The graphene transfer process was carried out as follows. A 100~nm-thick PC film ($0.5\text{ g}/15\text{ mL}$ $\text{CH}_2\text{Cl}_2$) was first spin-coated onto CVD-grown graphene on Cu and baked at $110^\circ\text{C}$ for 20 minutes on a hot plate. A $1.5~\mu\text{m}$-thick PPC film ($1.5\text{ g}/15\text{ mL}$ anisole) was then coated on top and baked at $100^\circ\text{C}$ for 20 minutes. The back-side graphene was removed by $\text{O}_2$ plasma treatment, and a 3D-printed frame of appropriate size and geometry was affixed to the PPC/PC/Gr/Cu foil stack. The copper foil was subsequently etched away using an $\text{HCl}/\text{H}_2\text{O}_2$ solution ($4\text{ mL}/2\text{ mL}$ in $100\text{ mL}$ $\text{H}_2\text{O}$). After etching, the frame holding the polymer/graphene stack was rinsed multiple times with deionized (DI) water.

The frame/polymer/graphene assembly was suspended over the target substrate in a vacuum chamber without direct contact and evacuated to $10^{-3}\text{ Torr}$ for 1 hour. The membrane was then softened by ramping a top heater to $50\text{--}60^\circ\text{C}$ for 10 minutes, inducing sagging. Gradual release of the bottom vacuum brought the membrane into contact with the substrate, with contact propagating from the center outward. After purging with $\text{N}_2$ or air, the chamber was opened, the frame removed, and the laminated sample baked at $120^\circ\text{C}$ for 1 hour. Sacrificial polymer layers were finally dissolved in $\text{CH}_2\text{Cl}_2$, rinsed with IPA, and dried under $\text{N}_2$.

\begin{figure}[htbp]
    \centering
    \includegraphics[width=\linewidth]{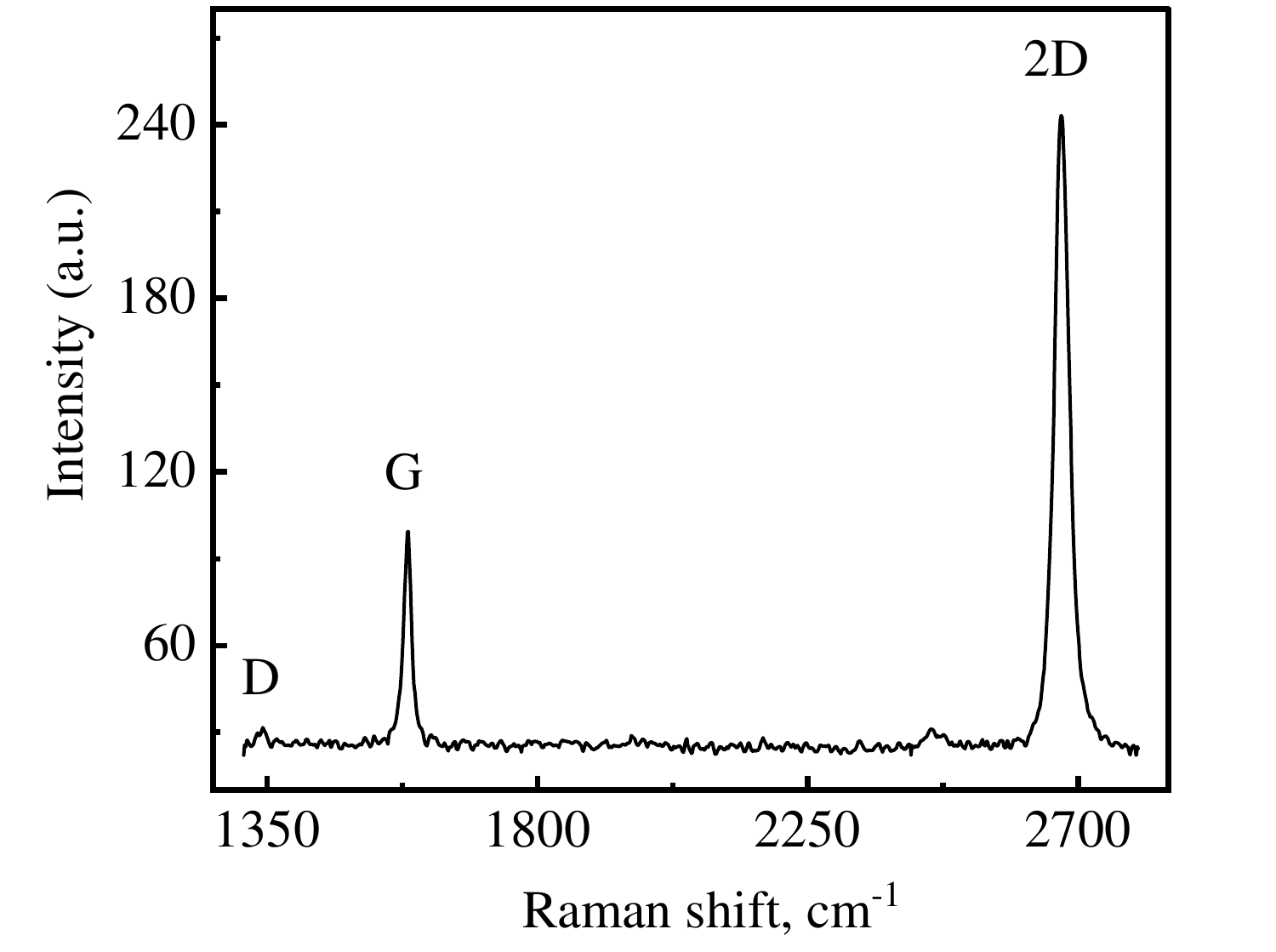} 
    \caption{Raman spectrum of CVD-grown graphene transferred onto the Si ring substrate. The sharp G and 2D peaks, with an intensity ratio ($I(2D)/I(G) \sim 2.1$) characteristic of monolayer graphene, confirm high crystalline quality, while the negligible D peak indicates a low defect density.}
    \label{fig:S_Raman}
\end{figure}

\vspace{1em}
\noindent \textit{Raman Characterization}---Raman spectroscopy was employed as a non-destructive, highly sensitive technique to evaluate the structural quality, layer count, and defect density of the synthesized graphene samples. Figure~\ref{fig:S_Raman} displays the characteristic Raman spectrum of the graphene film transferred onto the Si ring substrate.

Raman spectra were acquired using a Horiba LabRAM HR Evolution spectrometer with a $532\text{ nm}$ excitation wavelength and a laser power of $\sim 0.5\text{ mW}$ to avoid sample heating or oxidation in air. The laser was focused onto the sample using a $\times 100$ objective lens (NA $= 0.9$), and the scattered light was collected by the same lens, dispersed by a spectrometer operating at $1800\text{ grooves/mm}$, and detected by a thermoelectrically cooled CCD detector at $-60^\circ\text{C}$. All spectra were recorded under identical integration time, laser power, and focus conditions.

\FloatBarrier

The Raman spectra were collected from multiple positions across the sample and averaged. The resulting spectra exhibit a characteristic G peak at $\sim 1579.14\text{ cm}^{-1}$ with an average full-width at half-maximum FWHM (G) of $\sim 14.2\text{ cm}^{-1}$, and a 2D peak at $\sim 2671.9\text{ cm}^{-1}$ with an average FWHM (2D) of $\sim 25.7\text{ cm}^{-1}$. The defect-activated D peak at $\sim 1350\text{ cm}^{-1}$ is negligible, and the intensity ratio between the D and 2D peaks is $I(D)/I(G)<0.03$, attributed to the low defect density after transfer. The obtained $I(2D)/I(G) \sim 2.1$ and a single Lorentzian fit of the 2D peak are consistent with the single-layer nature of graphene. The recorded Raman spectra confirm the high-quality graphene layer after transfer across the entire Si ring substrate.

\section{Stiffnessometer Apparatus and Vector Potential Calibration}

\begin{figure}[htbp]
    \centering
    \includegraphics[width=1\linewidth]{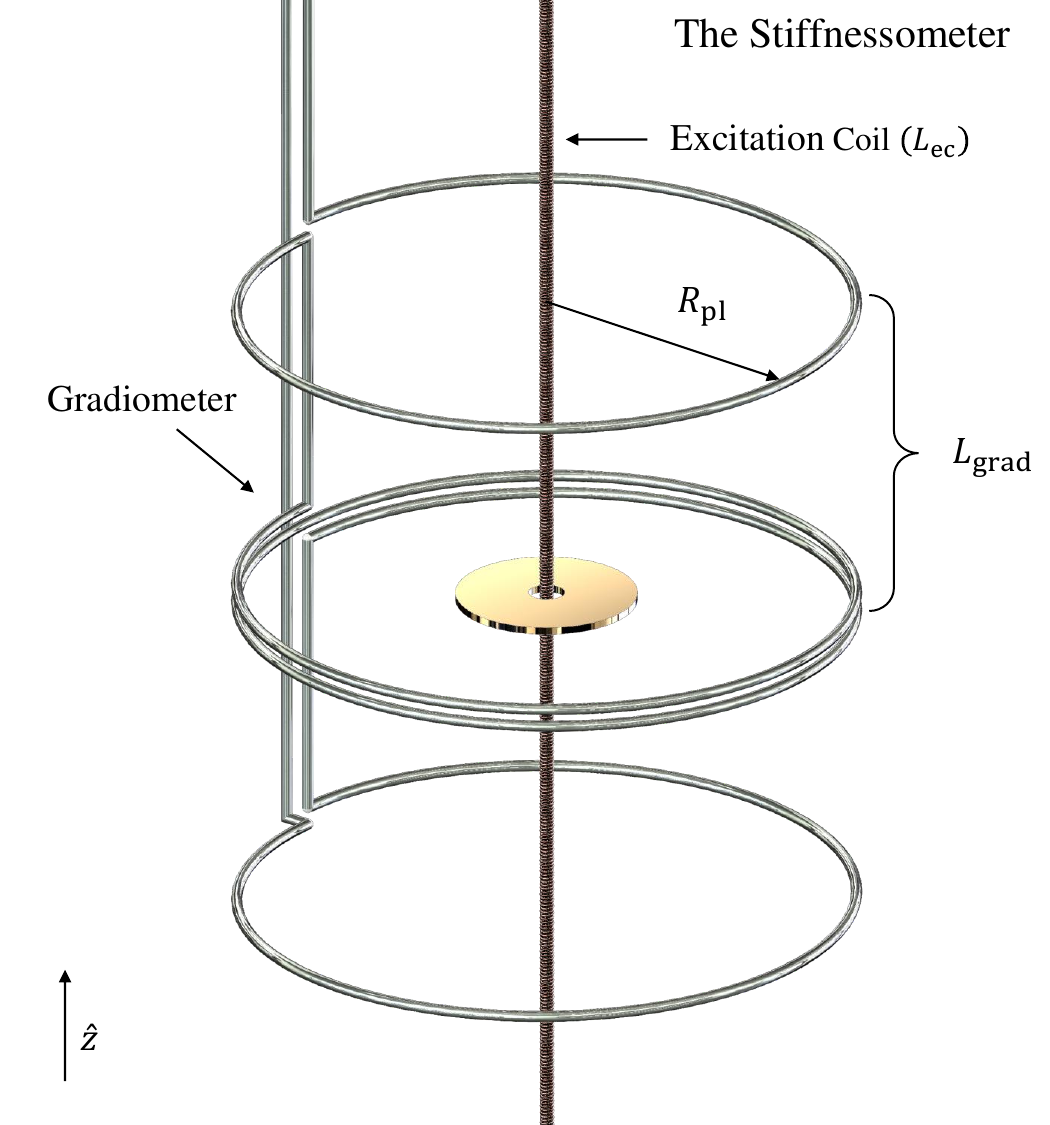} 
    \caption{{Schematic of the Stiffnessometer.} A long superconducting excitation coil of length $L_{\mathrm{ec}}$ penetrates the center of a ring-shaped sample. The assembly is oriented along the $z$-axis, coaxial with the MPMS3 second-order gradiometer detection coils (radius $R_{\mathrm{pl}}$ and baseline half-length $L_{\mathrm{grad}}$).}
    \label{fig:S_schematic}
\end{figure}

We implemented the Stiffnessometer on a commercial SQUID magnetometer (Quantum Design MPMS3). The MPMS3 detects the magnetic moment of a sample by translating it vertically along the $z$-axis through a set of superconducting detection coils configured as a second-order axial gradiometer, rather than a simple pickup loop \cite{MPMS3_manual, MPMS3_appnote}. The gradiometer consists of four loops: a central double-turn loop wound clockwise and two single-turn outer loops wound counter-clockwise located at a distance $L_{\mathrm{grad}} = 8.0\text{ mm}$ above and below the center. Each loop has a radius of $R_{\mathrm{pl}} = 8.5\text{ mm}$ (illustrated in Fig.~\ref{fig:S_schematic}). To first order, this counter-wound configuration inherently rejects uniform background magnetic fields and linear field gradients, inducing a current in the detection circuit only in response to localized magnetic field disturbances. 

As the sample moves along the $z$-axis, its magnetic field induces a position-dependent flux in the gradiometer, which is inductively coupled to the SQUID sensor. The sensor outputs a position-dependent voltage signal $V(z)$. For a localized point-like magnetic dipole located at position $z_0$, the theoretical voltage response detected across the gradiometer takes the general form \cite{MPMS3_appnote}:
\begin{equation}
    V(z) = S + W \left[ 2f(z) - f(z+L_{\mathrm{grad}}) - f(z-L_{\mathrm{grad}}) \right] \, ,
    \label{eq:V_z}
\end{equation}
where $S$ is a static baseline offset accounting for minor instrumental drift, $W$ is the fitted voltage amplitude parameter proportional to the magnetic moment, and $f(z)$ represents the geometric dipole coupling function for a single loop centered at $z_0$:
\begin{equation}
    f(z) = \frac{1}{\left[ R_{\mathrm{pl}}^2 + (z - z_0)^2 \right]^{3/2}} \, .
    \label{eq:f_z}
\end{equation}

The MPMS3 evaluates magnetic moments using two primary measurement modes \cite{MPMS3_manual}. In DC scan mode, raw voltage data $V(z)$ is recorded during a smooth vertical scan, and the macroscopic magnetic moment $m_s$ is extracted by fitting $V(z)$ to Eq.~(\ref{eq:V_z}). In Vibrating Sample Magnetometer (VSM) mode, the sample oscillates sinusoidally around the gradiometer center at a fixed frequency (amplitude $\sim 5\text{ mm}$), yielding high-throughput lock-in voltage measurements. Nominal moment resolution is better than $10^{-8}\text{ emu}$. Standard temperature control using $^4$He covers $1.8\text{--}400\text{ K}$, while a $^3$He insert extends the base temperature to $0.4\text{ K}$. Detailed hardware adaptations for the Stiffnessometer setup are given in Ref.~\cite{Mangel2020}.

The measured SQUID voltage is directly proportional to the total magnetic flux threading the gradiometer, $V(z) = \kappa\Phi_{\mathrm{grad}}(z)$. The magnetic flux generated by a localized point-like magnetic dipole $m$ threading a single pickup loop at an axial distance $z$ is given by $\Phi(z) = \frac{1}{2}\mu_0 m R_{\mathrm{pl}}^2 f(z)$. Therefore, the total flux coupled to the second-order gradiometer is:
\begin{equation}
    \Phi_{\mathrm{grad}}(z) = \frac{\mu_0 m R_{\mathrm{pl}}^2}{2} \left[ 2f(z) - f(z+L_{\mathrm{grad}}) - f(z-L_{\mathrm{grad}}) \right] \, .
    \label{eq:Phi_grad}
\end{equation}
By substituting Eq.~(\ref{eq:Phi_grad}) into the $V(z) = \kappa\Phi_{\mathrm{grad}}(z)$ proportionality and comparing it with Eq.~(\ref{eq:V_z}), we obtain the direct relationship between the fitted voltage amplitude $W$ and the magnetic moment $m$:
\begin{equation}
    W = \frac{1}{2} \kappa \mu_0 R_{\mathrm{pl}}^2 m \, .
    \label{eq:W_m}
\end{equation}
To determine the system-specific calibration factor $\kappa$, we measured a Palladium (Pd) reference standard ($m_{\mathrm{Pd}} = 0.0138\text{ emu}$ at $1\text{ T}$). Fitting its $V(z)$ profile to Eq.~(\ref{eq:V_z}) yielded a fit amplitude of $W_\mathrm{Pd} = 236.69\text{ V}\cdot\text{mm}^3$. The measured signal was multiplied by a factor of 100 to account for the SQUID range setting used during the measurement. Rearranging Eq.~(\ref{eq:W_m}) establishes the conversion factor:
\begin{equation}
    \kappa = 100\times\frac{2 W_\mathrm{Pd}}{\mu_0 R_{\mathrm{pl}}^2 m_{\mathrm{Pd}}} = 3.7754 \times 10^{10} \text{ V/Wb} \, .
    \label{eq:kappa}
\end{equation}

The excitation coil (EC) generating the applied vector potential is a home-built superconducting NbTi solenoid threading the ring sample perpendicularly. For standard $^4$He operation, the EC is a double-layer coil with a length of $L_{\mathrm{ec}} = 60\text{ mm}$ and $\sim 1.8\times 10^3$ turns. In the $^3$He setup, spatial constraints within the insert require a compact geometry; we employ a six-layer coil with $L_{\mathrm{ec}} = 30\text{ mm}$ and $\sim 5.2\times 10^3$ turns.

\begin{figure}[htbp]
    \centering
    \includegraphics[width=\linewidth]{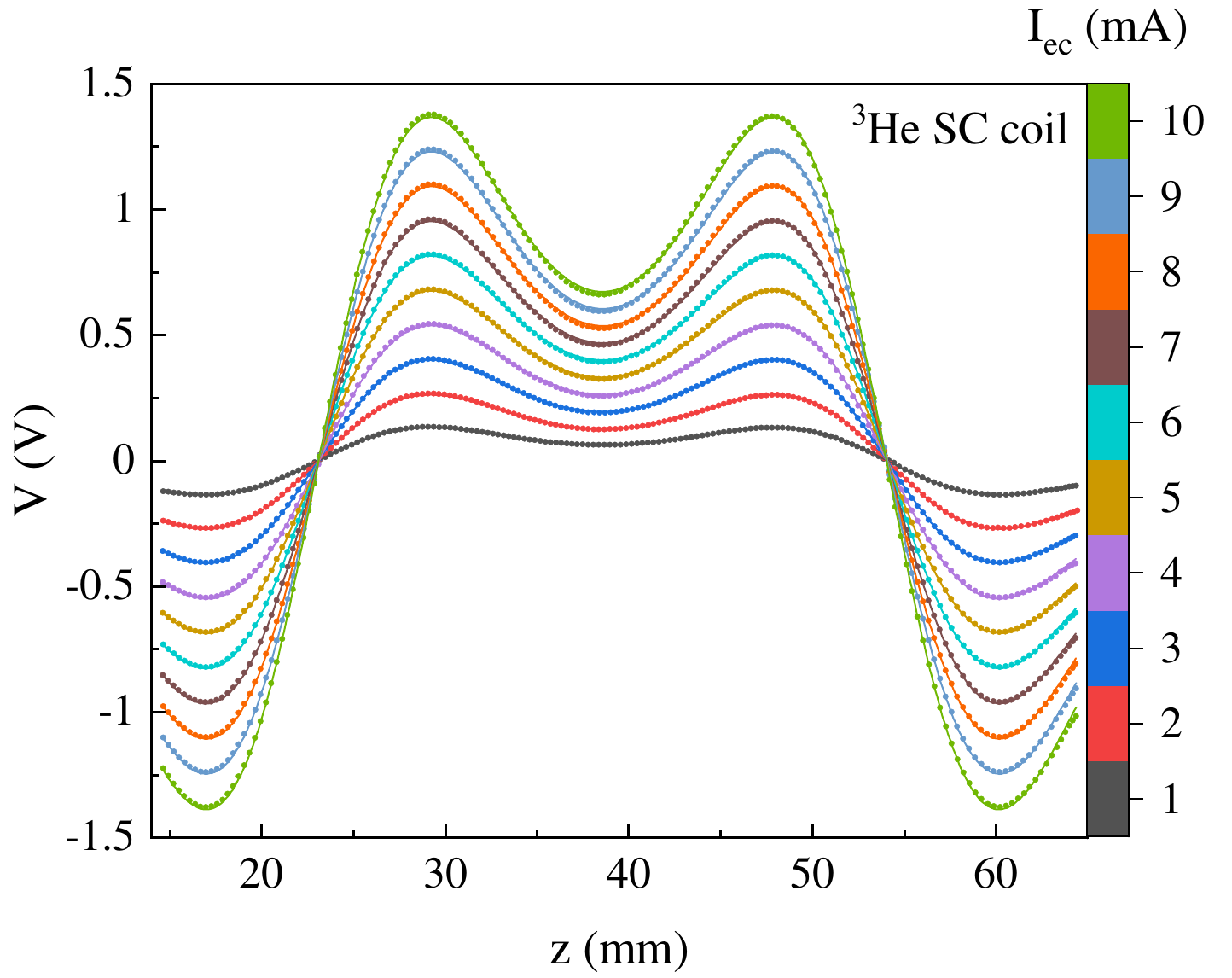} 
    \caption{{Voltage response of the $^3$He SC coil.} $V(z)$ measured for the $30\text{ mm}$ $^3$He SC coil in the MPMS3 gradiometer at various applied currents $I_{\mathrm{ec}}$ (color scale). Solid lines represent continuous analytical fits using Eq.~(\ref{eq:V_z}) with the integrated kernel $\widetilde{f}(z)$.}
    \label{fig:S_Vz_fit}
\end{figure}

Because a long solenoid acts as a continuous line of current loops rather than a point dipole, its $V(z)$ profile cannot be fitted with the point-dipole kernel $f(z)$. Instead, we model the coil as a continuous stack of infinitesimal dipoles. Let $m_{\mathrm{eff}} = \pi R_{\mathrm{eff}}^2 I_{\mathrm{ec}}$ represent the effective magnetic moment of a single loop of the coil with an effective radius $R_{\mathrm{eff}}$. The magnetic moment of an infinitesimal slice is defined as $\mathrm{d}m = (m_{\mathrm{eff}}/L_{\mathrm{ec}}) \mathrm{d}z'$, and we integrate the point-dipole response along the coil length $L_{\mathrm{ec}}$ centered at $z_0$:
\begin{equation}
    \widetilde{f}(z) = \int\limits_{z_0 - L_{\mathrm{ec}}/2}^{z_0 + L_{\mathrm{ec}}/2} \frac{1}{\left[ R_{\mathrm{pl}}^2 + (z - z')^2 \right]^{3/2}} \mathrm{d}z' \, .
    \label{eq:ftilde_integral}
\end{equation}
Evaluating this integral yields the analytical geometric kernel $\widetilde{f}(z)$ for the continuous coil:
\begin{align}
    \widetilde{f}(z) &= \frac{z - (z_0 - L_{\mathrm{ec}}/2)}{R_{\mathrm{pl}}^2 \sqrt{R_{\mathrm{pl}}^2 + (z - (z_0 - L_{\mathrm{ec}}/2))^2}} \nonumber \\
    &\quad - \frac{z - (z_0 + L_{\mathrm{ec}}/2)}{R_{\mathrm{pl}}^2 \sqrt{R_{\mathrm{pl}}^2 + (z - (z_0 + L_{\mathrm{ec}}/2))^2}} \, .
    \label{eq:ftilde_z}
\end{align}
The voltage response of the continuous long coil thus retains the exact gradiometer structure of Eq.~(\ref{eq:V_z}), but utilizes the integrated kernel $\widetilde{f}(z)$ in place of $f(z)$, scaled by a modified amplitude parameter $\widetilde{W} = W / L_{\mathrm{ec}}$. Figure~\ref{fig:S_Vz_fit} presents the raw and baseline-subtracted spatial voltage profile $V(z)$ measured for the $30\text{ mm}$ six-layer $^3$He coil in DC mode across different excitation currents $I_{\mathrm{ec}}$, alongside the analytical fits using $\widetilde{f}(z)$.

\begin{figure}[htbp]
    \centering
    \includegraphics[width=0.95\linewidth]{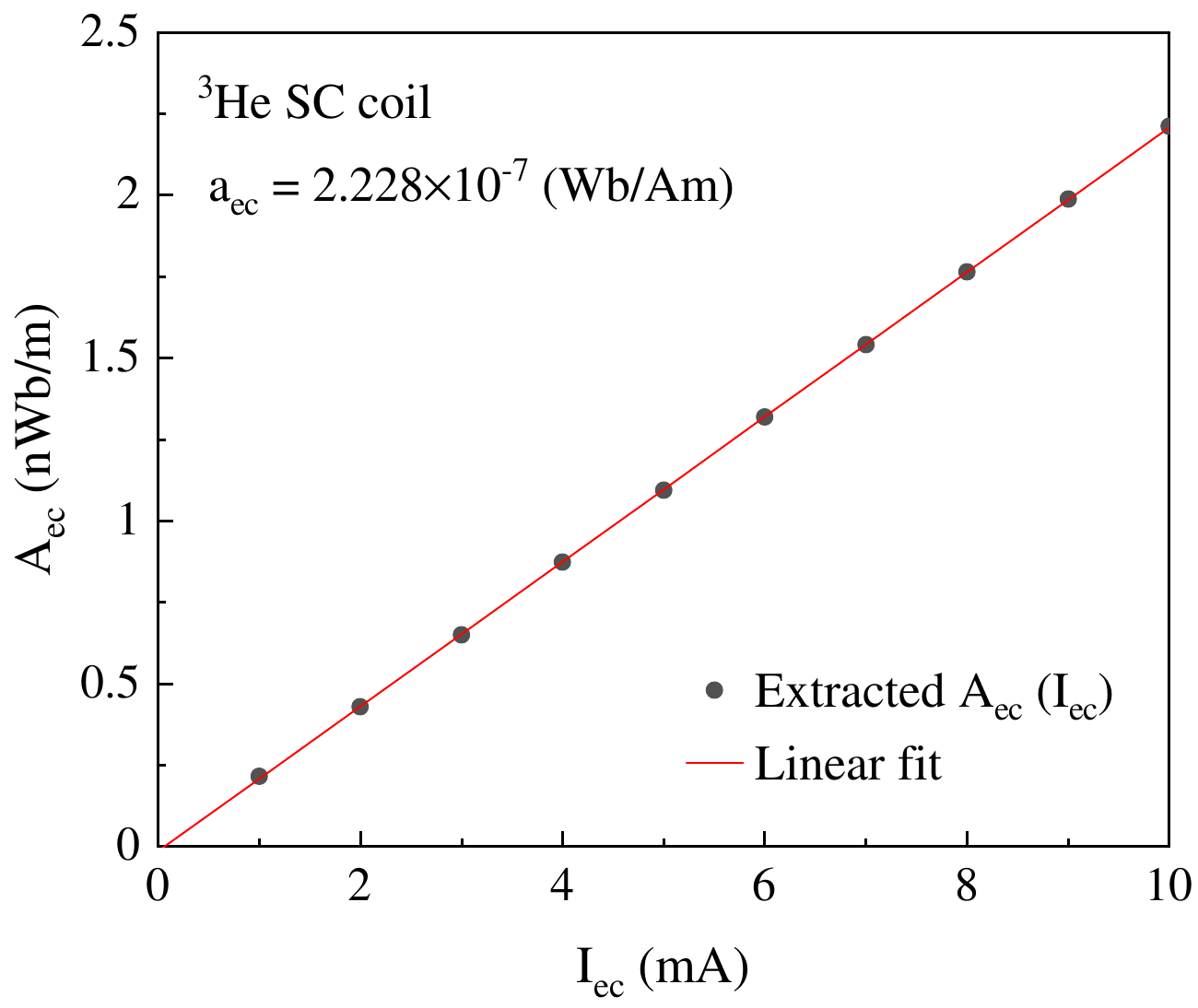} 
    \caption{{Vector potential calibration.} $A_{\mathrm{ec}}$ at the pick-up loop radius $R_{\mathrm{pl}}$ as a function of the applied excitation current $I_{\mathrm{ec}}$ for the $30\text{ mm}$ $^3$He coil. The solid red line indicates a linear fit, where the slope defines the characteristic conversion parameter $a_{\mathrm{ec}}$.}
    \label{fig:S_Aec_Iec}
\end{figure}

To analytically compute the continuous vector potential generated by the coil at the pick-up loop ($z=0$), we integrate the vector potential contribution of each infinitesimal dipole slice. The vector potential of a point dipole $m$ at an axial distance $z'$ is given by $A_{\mathrm{dipole}} = (\mu_0 m R_{\mathrm{pl}}) / (4\pi [R_{\mathrm{pl}}^2 + z'^2]^{3/2})$. Substituting our coil's slice $\mathrm{d}m = (m_{\mathrm{eff}}/L_{\mathrm{ec}})\mathrm{d}z'$ and integrating over the coil length yields:
\begin{align}
    A_{\mathrm{ec}} &= \frac{\mu_0 m_{\mathrm{eff}} R_{\mathrm{pl}}}{4\pi L_{\mathrm{ec}}} \int\limits_{-L_{\mathrm{ec}}/2}^{L_{\mathrm{ec}}/2} \frac{1}{\left[ R_{\mathrm{pl}}^2 + z'^2 \right]^{3/2}} \mathrm{d}z'= \nonumber\\
    &= \frac{\mu_0 m_{\mathrm{eff}}}{4\pi R_{\mathrm{pl}} \sqrt{R_{\mathrm{pl}}^2 + (L_{\mathrm{ec}}/2)^2}} \, .
    \label{eq:A_ec_integral}
\end{align}
From the continuous voltage fitting framework, the extracted amplitude parameter $\widetilde{W}$ absorbs the effective magnetic moment such that $\widetilde{W} = \kappa \mu_0 R_{\mathrm{pl}}^2 m_{\mathrm{eff}} / (2L_{\mathrm{ec}})$. Because $m_{\mathrm{eff}}$ is linearly proportional to $I_{\mathrm{ec}}$, the fitted amplitude $\widetilde{W}$ is also strictly proportional to the applied current. By isolating $m_{\mathrm{eff}}$ from this relationship and substituting it directly into Eq.~(\ref{eq:A_ec_integral}), $m_\mathrm{eff}$ and $\mu_0$ are eliminated. This exact conversion gives:
\begin{equation}
    A_{\mathrm{ec}}(R_{\mathrm{pl}}) = \frac{L_{\mathrm{ec}}\widetilde{W}}{2\pi \kappa R_{\mathrm{pl}}^3 \sqrt{R_{\mathrm{pl}}^2 + (L_{\mathrm{ec}}/2)^2}} \, .
    \label{eq:A_ec}
\end{equation}
Evaluating $A_{\mathrm{ec}}(R_{\mathrm{pl}})$ across all currents reveals the expected strictly linear dependence on $I_{\mathrm{ec}}$, as shown in Fig.~\ref{fig:S_Aec_Iec}. 

The slope of this linear relation defines the fundamental coil conversion constant, $a_{\mathrm{ec}} \equiv \mathrm{d} A_{\mathrm{ec}} / \mathrm{d} I_{\mathrm{ec}}$. The extracted values are $a_{\mathrm{ec}} = \SI{7.442e-8}{Wb/(A\cdot m)}$ for the $60\text{ mm}$ $^4$He coil and $a_{\mathrm{ec}} = \SI{2.228e-7}{Wb/(A\cdot m)}$ for the $30\text{ mm}$ six-layer $^3$He coil. During Stiffnessometer measurements of the superconducting rings, the applied magnetic flux $\Phi_{\mathrm{ec}}$ threading the ring is calculated directly via:
\begin{equation}
    \Phi_{\mathrm{ec}} = 2\pi R_{\mathrm{pl}} a_{\mathrm{ec}} I_{\mathrm{ec}} \, .
    \label{eq:Phi_ec}
\end{equation}

\section{$^3$He SC Coil Residual Signal and Stiffness Extraction}


In the low-temperature measurements of the $^3$He setup, deviations from the expected linear magnetic moment response to the applied current are observed in the low-flux regime. Analysis revealed that this anomalous signal originates from a self-induced superconducting state along the six-layer superconducting excitation coil itself. To explicitly characterize this phenomenon, independent measurements were performed using only the excitation coil and a bare Si substrate, without the superconducting sample. To accurately isolate this residual induced diamagnetic signal ($V_{\mathrm{res}}$), we applied a two-step subtraction protocol to the raw $V(z)$ data. First, static offsets were removed by subtracting the baseline signal acquired at zero applied excitation flux ($\Phi_{\mathrm{ec}} = 0$) at each respective temperature. Next, the signal measured at the corresponding applied flux at $T=3.5$~K is subtracted to eliminate the normal-state electromagnetic response of the bare coil. 

\begin{figure}[htbp]
    \centering
    \includegraphics[width=\linewidth]{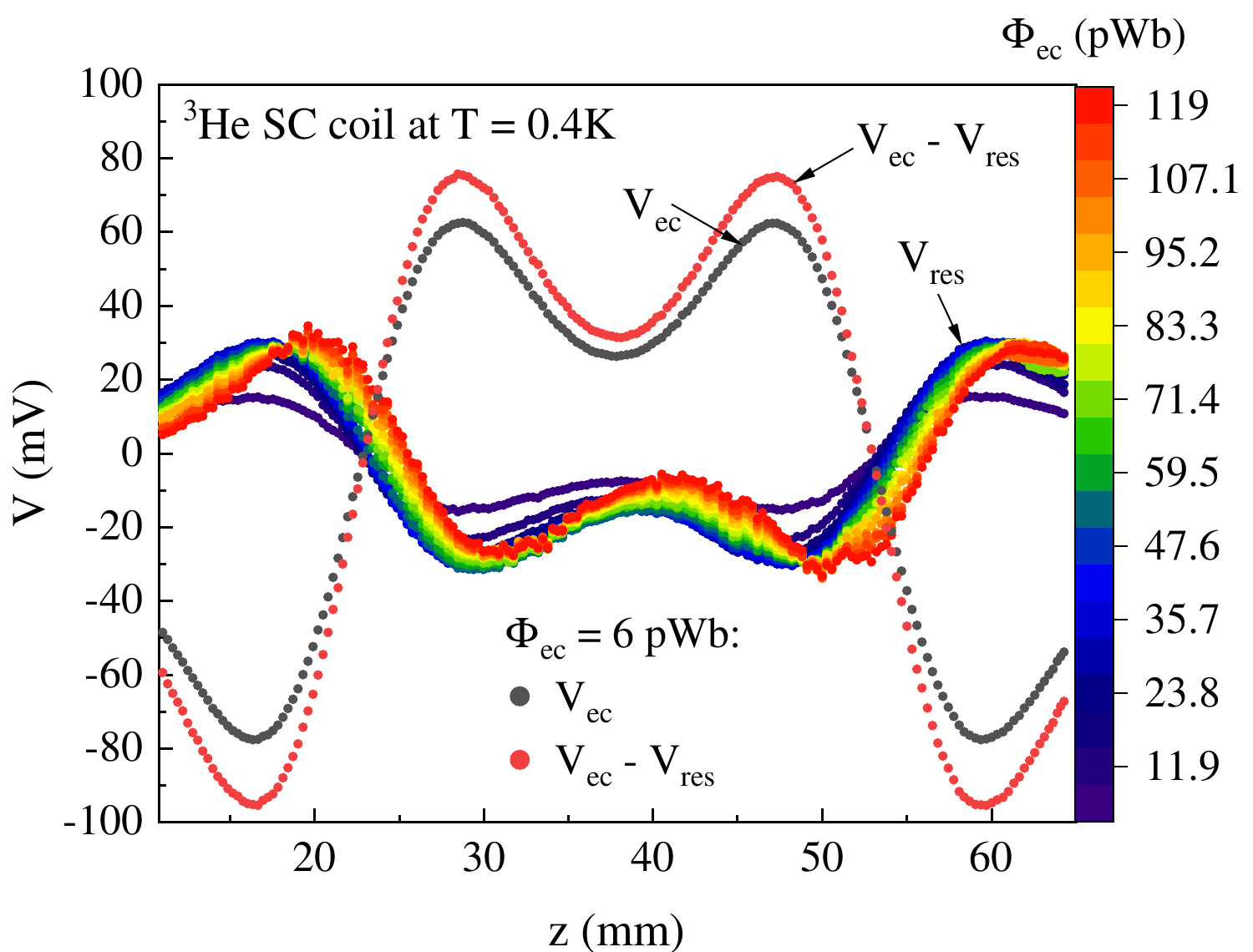} 
    \caption{{Residual induced signal at base temperature.} The residual induced diamagnetic signal ($V_{\mathrm{res}}$) originating from the superconducting coil at $T=0.4$~K, shown alongside the raw coil signal ($V_{ec}$) at the lowest applied flux ($\Phi_{\mathrm{ec}}=6$~pWb) before and after subtracting $V_{\mathrm{res}}$.}
    \label{fig:S_BG_0.4K}
\end{figure}

Figure~\ref{fig:S_BG_0.4K} presents $V_{\mathrm{res}}$ originating from the SC coil at $T=0.4$~K for different applied flux. The residual response is diamagnetic and exhibits its own critical flux threshold above which the signal saturates. On the same plot we also show the raw coil signal at the lowest applied flux of 6~pWb before and after subtracting $V_{\mathrm{res}}$. 

\begin{figure}[htbp]
    \centering
    \includegraphics[width=\linewidth]{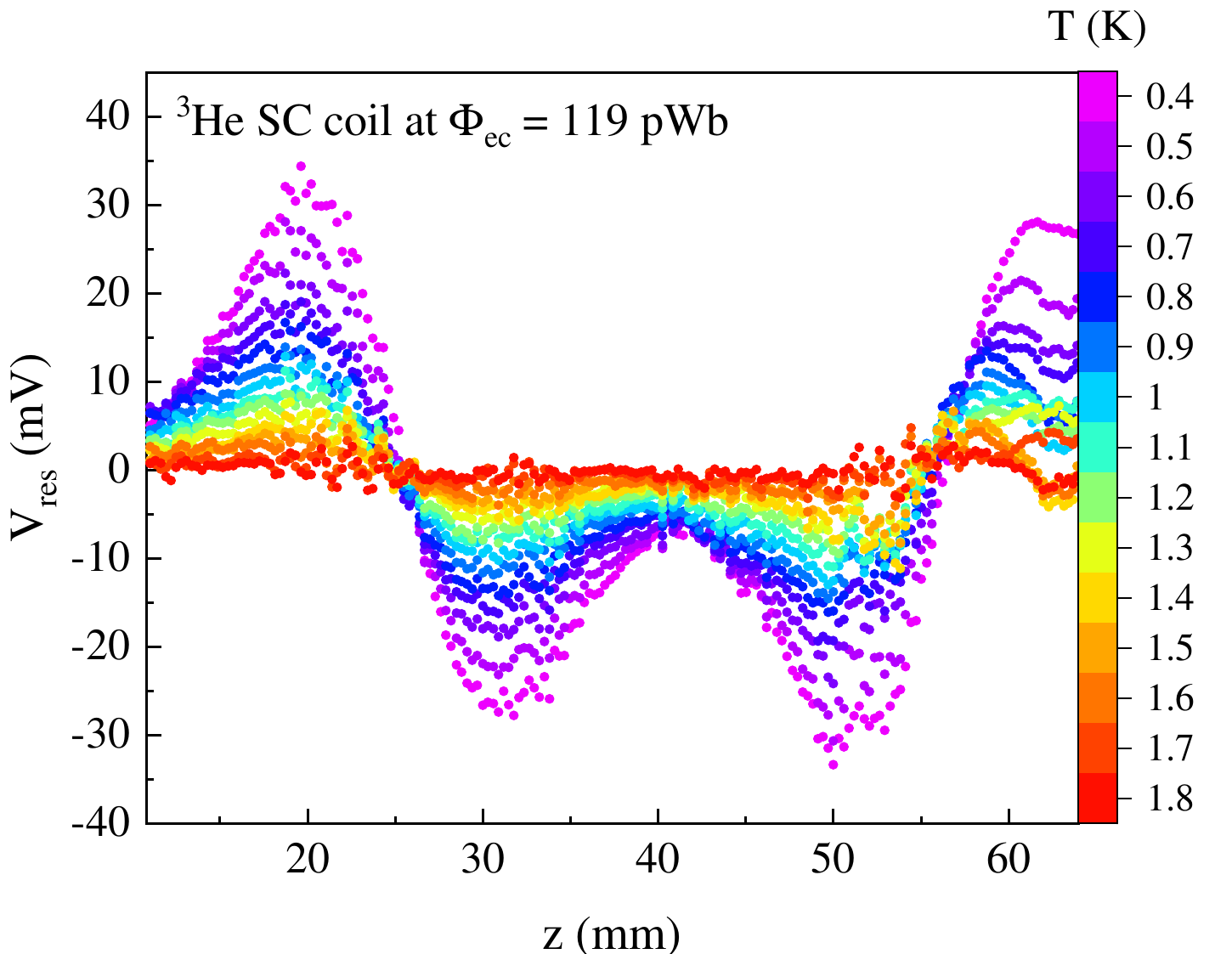} 
    \caption{{Temperature dependence of the residual signal.} The residual induced signal measured at the highest applied flux ($\Phi_{\mathrm{ec}}=119$~pWb) across all temperatures, illustrating the saturation of the self-induced superconducting state along the coil.}
    \label{fig:S_BG_T_dep}
\end{figure}

Figure~\ref{fig:S_BG_T_dep} illustrates the temperature dependence of the residual signal at a high applied flux ($\Phi_{\mathrm{ec}}=119$~pWb). The signal saturates at the position of the sample ($z=40$~mm) at low temperatures and decays above $1.5$~K.

Because the self-induced superconducting signal saturates above a certain flux threshold, its contribution to the derivative of the magnetic moment with respect to the applied flux ($dm_s/d\Phi_{\mathrm{ec}}$) vanishes at higher fluxes. Since the 2D superfluid stiffness $\rho_s^{2D}$ is extracted directly from this slope, we can accurately determine the genuine sample response by analyzing the flux regime where the coil's residual signal is saturated, provided the sample's magnetic moment response remains linear with the flux.

\begin{figure}[htbp]
    \centering
    \includegraphics[width=\linewidth]{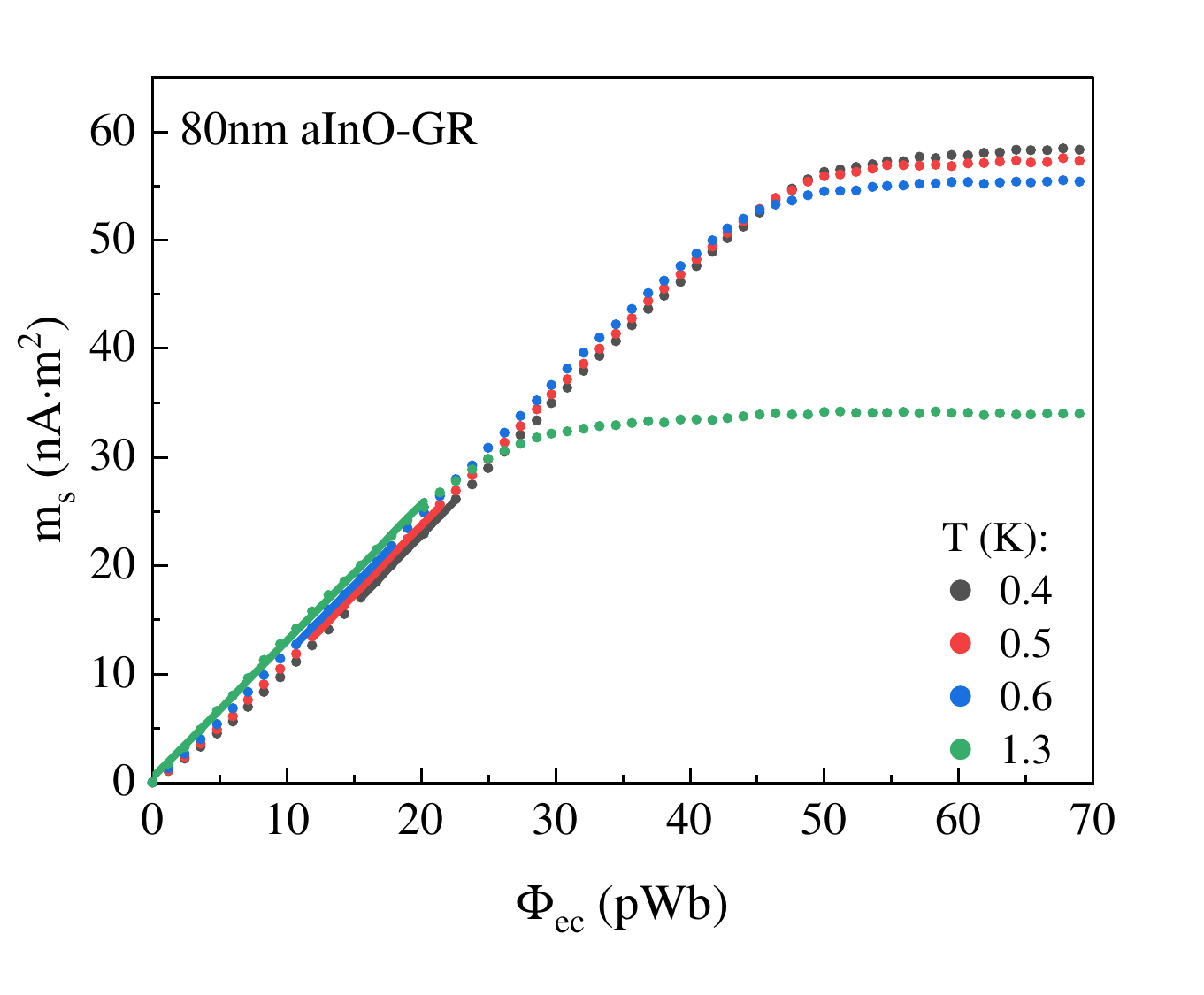} 
    \caption{{Slope extraction for stiffness calculation.} Magnetic moment versus applied flux at selected temperatures for the 80~nm aInO-GR ring. Solid lines indicate the regions of optimal slope extraction chosen by the algorithm. Notably, at $T=1.3$~K, the residual coil signal is negligible, and the algorithm begins the linear fit directly from zero flux.}
    \label{fig:S_extraction}
\end{figure}

To systematically execute this, we developed an extraction algorithm designed to identify the maximal and optimal slope. The algorithm prioritizes initiating the linear fit from the lowest possible flux. Figure~\ref{fig:S_extraction} demonstrates the magnetic moment versus flux at representative temperatures, highlighting the algorithm's slope extraction windows. At higher temperatures (e.g., $1.3$~K), where the self-induced SC signal of the coil is negligible, the algorithm naturally initiates the slope extraction directly from zero flux. At lower temperatures, the fitting window is dynamically shifted to higher fluxes to bypass the nonlinear residual contribution, yielding a reliable extraction of the sample's stiffness.

\section{Comparison of GFC and ZGFC Stiffness Measurements}
\label{sec:GFC_ZGFC_comparison}

\begin{figure}[htbp]
    \centering
    \includegraphics[width=\linewidth]{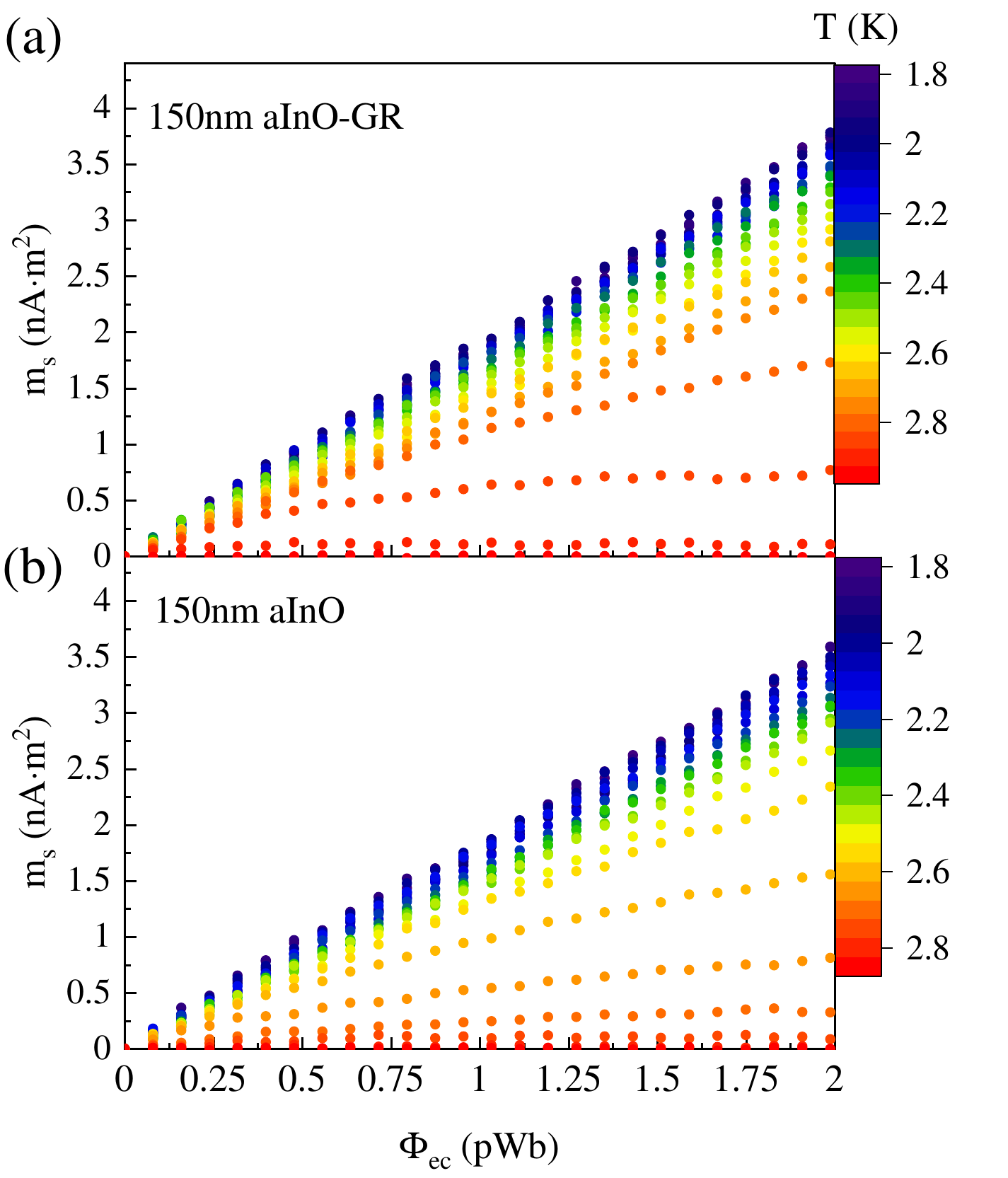}
    \caption{Low-flux ZGFC measurements of the 150~nm (a) aInO-GR and (b) pristine aInO rings. The magnetic moment $m_s$ is plotted versus excitation-coil flux $\Phi_{\mathrm{ec}}$ at stabilized temperatures indicated by the color scales. The stiffness is extracted from the slope in the linear response region of each curve.}
    \label{fig:S_ZGFC_150nm}
\end{figure}

We compared the stiffness obtained using GFC and ZGFC for the 150~nm pristine aInO and aInO-GR rings in the $^4$He setup. The additional ZGFC measurements for this comparison were performed only on this sample pair and at low excitation-coil fluxes, $\Phi_{\mathrm{ec}}\leq 2$~pWb. At each stabilized temperature, we measured the magnetic moment as a function of applied flux [Fig.~\ref{fig:S_ZGFC_150nm}] and extracted the two-dimensional superfluid stiffness $\rho_s^{2D}$ from the slope $\mathrm{d}m_s/\mathrm{d}\Phi_{\mathrm{ec}}$ in the linear response region.

\begin{figure}[htbp]
    \centering
    \includegraphics[width=\linewidth]{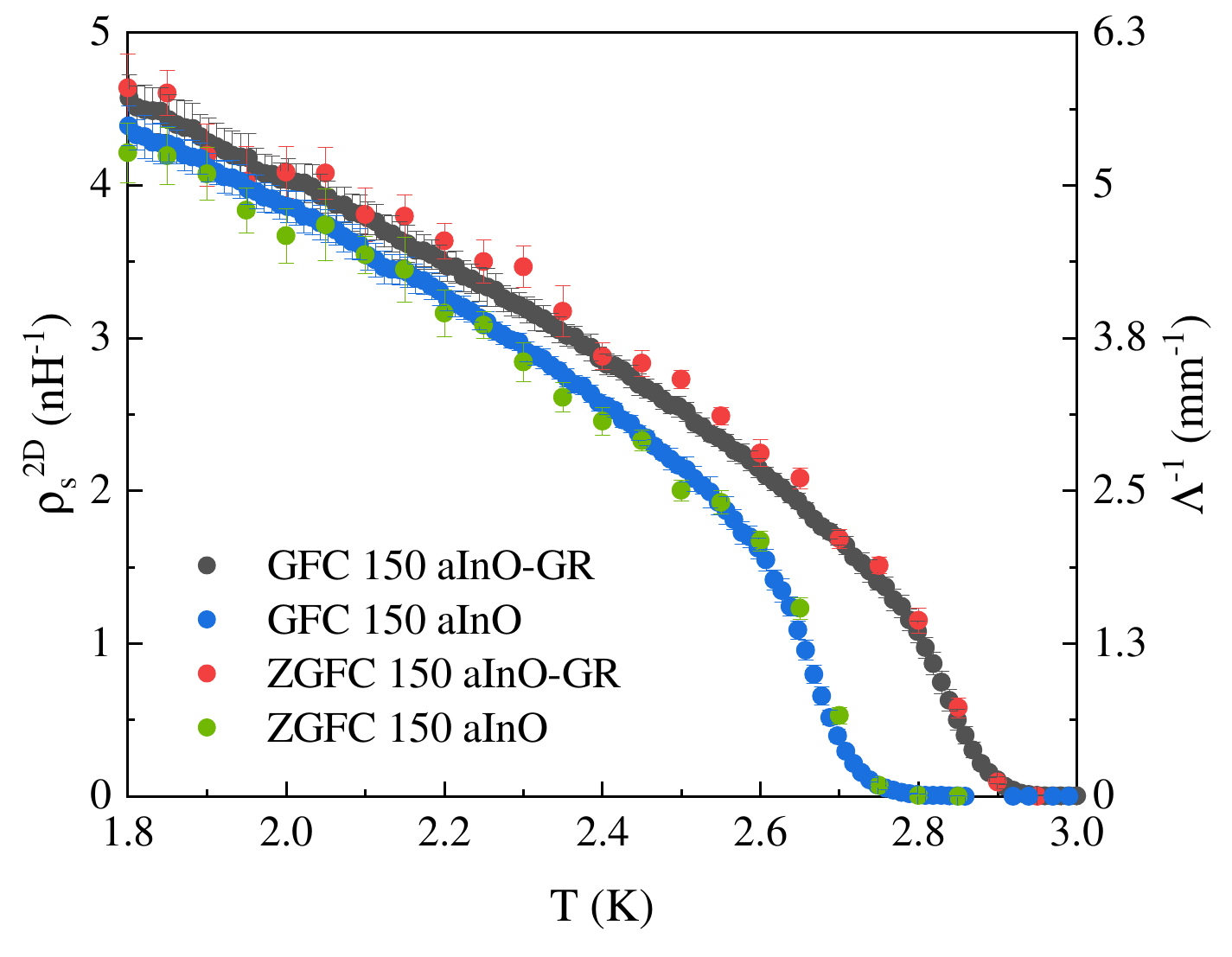}
    \caption{Comparison of the two-dimensional superfluid stiffness $\rho_s^{2D}$ obtained using GFC and ZGFC for the 150~nm aInO-GR and pristine aInO rings. The corresponding inverse Pearl length $\Lambda^{-1}$ is shown on the right axis. The extracted stiffness curves show comparable magnitudes and temperature dependence for the two protocols.}
    \label{fig:S_GFC_ZGFC_150nm}
\end{figure}

Figure~\ref{fig:S_GFC_ZGFC_150nm} compares the resulting stiffness with that obtained using GFC. The two protocols yield comparable stiffness values and reproduce the same temperature dependence for both samples, including the persistence of finite stiffness to higher temperatures in the hybrid ring. 

We preferentially use GFC in the $^4$He setup because continuous temperature sweeps in $^4$He exchange gas provide dense, thermally equilibrated sampling of the stiffness curve. In the $^3$He insert, weaker thermal coupling slows thermal equilibration between the stage thermometer and the sample, so a continuous sweep would introduce thermal lag; moreover, temperature control becomes unstable near $2.0$~K. We therefore stabilize the temperature at each measurement point and use ZGFC for the $^3$He measurements.
\FloatBarrier

\section{Collective Creep Model Derivation and Fit Parameters}

The magnetic moment relaxation in strongly disordered superconducting networks can be modeled phenomenologically within the framework of collective creep~\cite{Feigelman1989,Blatter1994}. We apply this framework to describe thermally activated relaxation through phase slips in the electronically inhomogeneous superconducting network.

The relaxation of the macroscopic circulating supercurrent density $J$ is described by the Arrhenius rate equation:
\begin{equation}
\frac{\partial J}{\partial t} = -A \exp\left[-\frac{U(J)}{k_B T}\right] \, ,
\end{equation}
where $A$ is a positive relaxation prefactor with units of current density per unit time, $k_B$ is the Boltzmann constant, and $T$ is the temperature. Here, $J$ denotes the magnitude of the circulating current density. We use the current-dependent activation barrier
\begin{equation}
U(J) = \frac{U_c}{\mu} \left[ \left(\frac{J_c}{J}\right)^\mu - 1 \right] \, ,
\end{equation}
where $U_c$ sets the barrier energy scale, $J_c$ is the critical current density at which the barrier vanishes, and $\mu$ is the glassy exponent characterizing the creep process.

In the Stiffnessometer geometry, the induced screening current circulates around the ring. Assuming that its spatial profile remains approximately fixed during relaxation, the magnitude of the measured magnetic moment is proportional to the circulating current density ($m_s \propto J$). We can therefore rewrite the activation barrier in terms of the measured magnetic moment:
\begin{equation}
U(m_s) = \frac{U_c}{\mu} \left[ \left(\frac{m_c}{m_s}\right)^\mu - 1 \right] \, ,
\end{equation}
where $m_c$ is the magnetic moment corresponding to the critical state.

Inserting this barrier into the Arrhenius rate equation gives:
\begin{equation}
\frac{\partial m_s}{\partial t} = -A^\prime \exp\left\{ -\frac{U_c}{\mu k_B T} \left[ \left(\frac{m_c}{m_s}\right)^\mu - 1 \right] \right\} \, ,
\end{equation}
where $A^\prime$ is the corresponding relaxation prefactor, with units of magnetic moment per unit time. In the standard logarithmic approximation, $U[m_s(t)]\simeq k_B T\ln(t/t_0)$, with $t_0$ treated as an effective characteristic time~\cite{Yeshurun1996}. Substituting the barrier into this relation gives
\begin{equation}
m_s(t) = m_c \left[ 1 + \frac{\mu k_B T}{U_c} \ln\left(\frac{t}{t_0}\right) \right]^{-1/\mu} \, .
\end{equation}

Experimentally, we normalize the decay to the first recorded measurement $m_1 \equiv m_s(t_1)$ at $t_1 \simeq 30$~s. Evaluating the ratio of $m_1$ to $m_s(t)$ yields:
\begin{equation}
\left( \frac{m_1}{m_s(t)} \right)^\mu = \frac{1 + \frac{\mu k_B T}{U_c} \ln\left(\frac{t}{t_0}\right)}{1 + \frac{\mu k_B T}{U_c} \ln\left(\frac{t_1}{t_0}\right)} \, .
\end{equation}

Using $\ln(t/t_0) = \ln(t_1/t_0) + \ln(t/t_1)$, we obtain
\begin{equation}
\left( \frac{m_1}{m_s(t)} \right)^\mu = 1 + \frac{\frac{\mu k_B T}{U_c}}{1 + \frac{\mu k_B T}{U_c} \ln\left(\frac{t_1}{t_0}\right)} \ln\left(\frac{t}{t_1}\right) \, .
\end{equation}

We define the effective relaxation energy scale at the beginning of the measurement window as
\begin{equation}
U_{\mathrm{eff}} \equiv U_c + \mu k_B T \ln\left(\frac{t_1}{t_0}\right) \, .
\end{equation}

Substituting $U_{\mathrm{eff}}$ gives the practical collective creep interpolation formula~\cite{Yeshurun1996}:
\begin{equation}
\frac{m_s(t)}{m_1} = \left[ 1 + \frac{\mu k_B T}{U_{\mathrm{eff}}} \ln\left(\frac{t}{t_1}\right) \right]^{-1/\mu} \, .
\end{equation}

Tables~\ref{tab:U_eff_t1} and \ref{tab:mu} summarize the parameters for the pristine aInO and aInO-GR rings across all measured temperatures. Table~\ref{tab:U_eff_t1} gives the initial recording times $t_1$ and the fitted effective energy scales $U_{\mathrm{eff}}$. The tabulated energy scales are quoted in kelvin, corresponding to energies divided by $k_B$. Table~\ref{tab:mu} gives the fitted glassy exponents $\mu$. Their negative values are consistent with plastic-creep phenomenology~\cite{Abulafia1996,Griessen1997}.

\onecolumngrid

\begin{table}[htbp]
\centering
\normalsize
\setlength{\tabcolsep}{2pt}
\renewcommand{\arraystretch}{1.08}
\caption{{Effective activation energy and initial recording time.} Extracted values of initial recording time ($t_1$) in seconds and effective activation energy ($U_{\mathrm{eff}}$) in kelvin for all samples across measured temperatures. Parentheses give uncertainties in the last quoted digit.}
\label{tab:U_eff_t1}

\begin{tabular*}{\textwidth}{@{\extracolsep{\fill}}l*{12}{c}@{}}
\toprule
& \multicolumn{2}{c}{\shortstack{\textbf{aInO-GR}\\\textbf{150 nm}}}
& \multicolumn{2}{c}{\shortstack{\textbf{aInO}\\\textbf{150 nm}}}
& \multicolumn{2}{c}{\shortstack{\textbf{aInO-GR}\\\textbf{80 nm}}}
& \multicolumn{2}{c}{\shortstack{\textbf{aInO}\\\textbf{80 nm}}}
& \multicolumn{2}{c}{\shortstack{\textbf{aInO-GR}\\\textbf{50 nm}}}
& \multicolumn{2}{c}{\shortstack{\textbf{aInO}\\\textbf{50 nm}}} \\
\midrule
\textbf{T (K)}
& $t_1$ (s) & $U_{\mathrm{eff}}$ (K)
& $t_1$ (s) & $U_{\mathrm{eff}}$ (K)
& $t_1$ (s) & $U_{\mathrm{eff}}$ (K)
& $t_1$ (s) & $U_{\mathrm{eff}}$ (K)
& $t_1$ (s) & $U_{\mathrm{eff}}$ (K)
& $t_1$ (s) & $U_{\mathrm{eff}}$ (K) \\
\midrule
1.8 & 27.0 & $84(2)$ & 25.6 & $56(2)$ & 34.1 & $41(1)$ & 27.6 & $13(1)$ & 25.4 & $19(2)$ & 25.5 & $6(3)$ \\
1.9 & 26.8 & $82(1)$ & 26.1 & $53(2)$ & 25.1 & $35(1)$ & 26.3 & $10(2)$ & 24.7 & $13(1)$ & 26.3 & $5(1)$ \\
2.0 & 26.2 & $81(2)$ & 25.4 & $50(2)$ & 26.0 & $28(1)$ & 26.2 & $8(2)$ & 25.4 & $8(2)$ & 27.0 & $6(1)$ \\
2.1 & 23.8 & $75(2)$ & 24.0 & $45(2)$ & 31.7 & $22(2)$ & 25.2 & $7(2)$ & 25.6 & $5(2)$ & - & - \\
2.2 & 25.5 & $69.5(9)$ & 25.4 & $39(3)$ & 35.6 & $18(1)$ & 25.6 & $6(1)$ & 27.2 & $4(3)$ & - & - \\
2.3 & 24.2 & $64(2)$ & 27.1 & $34(3)$ & 30.8 & $11(2)$ & 26.5 & $6(2)$ & - & - & - & - \\
2.4 & 25.4 & $56(2)$ & 24.4 & $27(2)$ & 33.6 & $5(2)$ & - & - & - & - & - & - \\
2.5 & 24.6 & $49(2)$ & 24.0 & $18(2)$ & - & - & - & - & - & - & - & - \\
2.6 & 23.9 & $39(2)$ & 26.1 & $6(3)$ & - & - & - & - & - & - & - & - \\
2.7 & 25.2 & $29(2)$ & - & - & - & - & - & - & - & - & - & - \\
2.8 & 27.2 & $13(2)$ & - & - & - & - & - & - & - & - & - & - \\
\bottomrule
\end{tabular*}
\end{table}

\begin{table}[htbp]
\centering
\normalsize
\setlength{\tabcolsep}{3pt}
\renewcommand{\arraystretch}{1.08}
\caption{Extracted values of the glassy exponent ($\mu$) for all samples across measured temperatures. Parentheses give uncertainties in the last quoted digit.}
\label{tab:mu}

\begin{tabular*}{\textwidth}{@{\extracolsep{\fill}}l*{6}{c}@{}}
\toprule
& \shortstack{\textbf{aInO-GR}\\\textbf{150 nm}}
& \shortstack{\textbf{aInO}\\\textbf{150 nm}}
& \shortstack{\textbf{aInO-GR}\\\textbf{80 nm}}
& \shortstack{\textbf{aInO}\\\textbf{80 nm}}
& \shortstack{\textbf{aInO-GR}\\\textbf{50 nm}}
& \shortstack{\textbf{aInO}\\\textbf{50 nm}} \\
\midrule
\textbf{T (K)} & $\mu$ & $\mu$ & $\mu$ & $\mu$ & $\mu$ & $\mu$ \\
\midrule
1.8 & $-1.01(1)$ & $-0.97(1)$ & $-1.01(1)$ & $-0.60(2)$ & $-0.92(1)$ & $-0.50(3)$ \\
1.9 & $-0.99(2)$ & $-0.93(1)$ & $-1.00(4)$ & $-0.36(3)$ & $-0.87(1)$ & $-0.4(1)$ \\
2.0 & $-1.00(2)$ & $-0.84(1)$ & $-0.78(6)$ & $-0.22(1)$ & $-0.61(1)$ & $-0.22(2)$ \\
2.1 & $-0.91(1)$ & $-0.61(1)$ & $-0.67(3)$ & $-0.22(1)$ & $-0.32(2)$ & - \\
2.2 & $-0.82(1)$ & $-0.66(1)$ & $-0.78(1)$ & $-0.34(1)$ & $-0.31(2)$ & - \\
2.3 & $-0.87(3)$ & $-0.62(1)$ & $-0.59(2)$ & $-0.41(4)$ & - & - \\
2.4 & $-0.80(2)$ & $-0.83(1)$ & $-0.27(3)$ & - & - & - \\
2.5 & $-0.61(3)$ & $-0.85(1)$ & - & - & - & - \\
2.6 & $-0.24(1)$ & $-0.36(1)$ & - & - & - & - \\
2.7 & $-0.63(1)$ & - & - & - & - & - \\
2.8 & $-0.53(1)$ & - & - & - & - & - \\
\bottomrule
\end{tabular*}
\end{table}


\FloatBarrier
\bibliographystyle{apsrev4-2}
\bibliography{refs}